\documentclass[a4paper]{article}
\usepackage{amsmath,amsthm,amssymb}
\usepackage{tikz}
\usepackage{url}
\usepackage[only,llbracket,rrbracket]{stmaryrd}
\usepackage{graphicx}
\usepackage[hidelinks,bookmarks=false]{hyperref}
\hypersetup{
   pdfauthor={L.Csirmaz and E.P.Csirmaz},
   pdftitle={On the Structure and Geometry of the Ingleton Region for Pairs of Random Variables},
   bookmarksopen=false,
   pdfkeywords={entropy; mutual information; Ingleton inequality; Ingleton region;Ingleton score; non-convex optimization},
}

\title{On the Structure and Geometry of the Ingleton Region for Pairs
of Random Variables}

\author{Laszlo Csirmaz $^{1,2,*}$ and {Elod P. Csirmaz} $^{1,*}$ }

\date{\footnotesize\raggedright\setlength\parindent{20pt}
$^{1}$ \space {Alfr\'ed R\'enyi Institute of Mathematics, Budapest, Hungary}
\\
$^{2}$ \space {Institute of Information Theory and Automation, Prague, Czech Republic}
\\
$^{*}$ \space {csirmaz@renyi.hu} \\
}

\newtheorem{Theorem}{Theorem}
\newtheorem{Claim}{Claim}
\newtheorem{Conjecture}{Conjecture}

\theoremstyle{definition}
\newtheorem{Definition}{Definition}

\def\funding{\noindent\textbf{Funding: }}
\def\dataavailability{\noindent\textbf{Data Availability: }}

\def\ent(#1){\llbracket#1\rrbracket}
\def\H{\mathbf H}
\def\I{\mathbf I}
\def\W{\mathcal W}
\def\R{\mathbb R}
\DeclareMathOperator\Prob{\mathrm{Prob}} 
\DeclareMathOperator\cl{\mathrm{c\kern0.1pt l}}     
\DeclareMathOperator\conv{\mathrm{conv}}  
\DeclareMathOperator\Et{\mathrm{Et}}     
\DeclareMathOperator\ingsc{\mathrm{It}} 
\newcommand\een{\stackrel{(n)}{=}}       
\newcommand\eqdef{\stackrel{\mathrm{def}}{=}}
\let\norm\|
\def\|{\mkern 1mu{|}\mkern 1mu}          
\def\m#1{\,{#1}\,}
\newcommand\ing{\Box}

\let\phi\varphi
\let\eps\varepsilon

\def\<{\langle}\def\>{\rangle}

\begin{document}

\maketitle

\begin{abstract}
Investigating the Ingleton expression for four random variables is a
notoriously difficult problem in information theory. When the two primary
variables are fixed, the Ingleton value is, up to a constant shift, the sum
of two conditional and one unconditional mutual information terms determined
by the auxiliary variables. We define the Ingleton region
as the closure of the set of triplets formed by these three terms;
the stabilized region uses many independent copies of the pair.
We prove some general theoretical properties; in particular, the
stabilized region is a convex set.
We estimate the boundary of the region numerically, first by gradient
descent, then by a dedicated optimization method, for
the necklace distribution formed by the two endpoints of a uniformly random
edge of an eight-cycle graph, and for symmetric binary erasure distributions. The
results indicate that the boundary of the Ingleton region is, in general, neither convex nor
concave, that it can have creases, and that arbitrarily large alphabets are
necessary for the auxiliary variables. For one erasure distribution we
conjecture an explicit description of the region, which differs from the
stabilized region. Finally, we state a conjecture on the minimal Ingleton value for the
eight-bead necklace distribution.

\medskip\noindent
\textbf{Keywords: }
{entropy; mutual information; Ingleton inequality; Ingleton region;
Ingleton score; non-convex optimization}

\smallskip\noindent
\textbf{MSC: }
{94A17; 94A15; 05B35; 90C26; 65K10}

\end{abstract}

\def\H{\mathbf H} 

\section{Introduction}

Ingleton's inequality plays an important role in the geometry of the
four-variable entropy region. It was originally stated in \cite{ingleton} as
a necessary condition for a matroid to be linearly representable over some
division ring through an analysis of the Vámos matroid, the prototypical
example of a non-linear matroid \cite{oxley}. In the late 1990s, through a
series of works by F.~Mat\'u\v s and M.~Studen\'y
\cite{Ma.Stud,mat95,mat99}, the Ingleton inequality emerged as a crucial
parameter in the geometric description of the four-variable entropy region,
denoted by $\Gamma^*_{\!4}$ \cite{yeung-book}. Conditional
versions of the Ingleton inequality, which hold under additional
conditional independence constraints, were studied in
\cite{studeny21,boege24}. For a more recent and
comprehensive overview of these results, consult \cite{MP20}. The normalized
amount by which a distribution violates Ingleton's inequality can be taken
as a measure of how far this distribution is from being linearly representable.
This amount is frequently referred to as the \emph{Ingleton score} of the
distribution. The worst possible Ingleton violation has been the subject of
extensive research. After heavy numerical optimization, Dougherty et al.\
formulated in \cite{DFZ11} the \emph{four-atom conjecture}, stating that the
lowest possible Ingleton violation is achieved by a concrete four-atom
distribution. The conjecture was supported by the group-theoretic
computational search of Mao, Thill and Hassibi \cite{hassibi}, which provided
concrete small-case data points on how Ingleton violations behave in
practice. In \cite{entreg}, however, the conjecture was refuted. Using a
large-scale numerical search over group representations, Boston and Nan
\cite{boston} found an even lower score. The lowest Ingleton score to date has
been obtained in the recent breakthrough of S\o ren Riis \cite{riis}. Recently,
it has also been shown that subgroups of metacyclic groups never violate the
Ingleton inequality, while supersoluble groups can \cite{craven26}. In the
other direction, Chang \cite{chang} proved a lower bound on the worst possible
Ingleton violation using non-Shannon entropy inequalities. In spite of these results, 
a sizable gap remains.

Investigating the behavior of the Ingleton expression is a notoriously
difficult problem, both theoretically and numerically \cite{boston,optimizing}.
Motivated by the
\emph{tension region}, introduced by Prabhakaran and Prabhakaran in
\cite{tension-tit,tension},
which fixes two primary random variables and considers the entropy profile of
the triplets when a third, jointly distributed auxiliary variable is added,
we define the Ingleton region of a pair of random variables from the mutual
information triplets appearing in the Ingleton expression as the auxiliary
variables vary. Both the tension and the Ingleton regions were investigated, in
disguise, in \cite{matv-rom1}. We prove some general properties of the
Ingleton region and of its stabilized version, defined through independent
copies of the pair; in particular, the stabilized region is always convex,
while the Ingleton region itself, as our computations show, is generally
not convex, and its lower envelope is not concave. The main challenge was to compute the region
numerically for the particular distribution in which the two main variables
are the endpoints of a uniformly
chosen edge of an eight-cycle---called the $n=4$ necklace distribution. A first
approximation by gradient descent was followed by a dedicated optimization,
resulting in an explicit collection of minimizer distributions on a $401\times401$
grid. We investigate how the optimal auxiliary
distributions change along the boundary of the region, and relate these
changes to the creases of the surface. The same optimization was applied to
symmetric binary erasure distributions. In one case we conjecture that the
numerically obtained region is the exact one, in which case it differs
from the stabilized region. Finally, we give an explicit family of auxiliary
distributions for necklace distributions of every even size, conjecture
that for the eight-cycle it attains the minimal Ingleton value, and indicate
why this pattern is unlikely to give the optimum for longer cycles.

Most of the works cited above study a single scalar quantity: the Ingleton
score of a single distribution, or the validity of the Ingleton inequality
under additional, possibly approximate, conditional independence constraints
\cite{studeny21,boege24,matv-rom1}. Our approach differs in two respects.
First, we fix the pair $(a,b)$ and consider all of its extensions by two
auxiliary variables. Second, instead of the single value of the Ingleton
expression, we record the three terms in which the auxiliary variables
enter, and study the set formed by these triplets. The Ingleton score of the
pair is the lowest point of this set in a fixed direction, while the rest of
the set shows how the three terms can be traded off against each other. This
parallels the way the tension region refines the G\'acs--K\"orner common
information and related quantities \cite{tension-tit}.

The rest of the paper is organized as follows. Section~\ref{sec:defs}
recalls the basic definitions and notation, defines the tension and the
Ingleton regions together with their stabilized versions, proves their
basic properties, and introduces the Ingleton score of a pair.
Section~\ref{sec:necklace} introduces the necklace distributions.
Section~\ref{sec:gradient} describes the first numerical approximation by
gradient descent, and Section~\ref{sec:optim} the dedicated optimization
and its result for the $n=4$ necklace distribution. The structure of the
optimal auxiliary distributions is analyzed in Section~\ref{sec:visual}.
Section~\ref{sec:examples} discusses symmetric binary erasure distributions,
and Section~\ref{sec:ing-necklace} the Ingleton score of necklace
distributions. Finally, Section~\ref{sec:conc} summarizes the results and
lists some open problems.


\section{Definitions and basic properties}\label{sec:defs}

All sets are finite, and all distributions have finite support. Sets are
denoted by uppercase letters, such as $K$, $L$, and elements of these sets,
as well as discrete random variables, by lowercase letters. The union sign
and the curly brackets around singletons are often omitted; thus $Ka$ is the
set $K\cup\{a\}$.

The Shannon entropy of the discrete random variable $a$ is
\begin{equation*}
   \H(a) \eqdef \sum_i -p_i \log(p_i),
\end{equation*}
where $a$ takes (finitely many) different values with probabilities $p_i$.
To ease notation, entropy is calculated using natural logarithms and, by
definition, $0\log 0$ is zero. The exceptions are
Sections~\ref{subsec:result} and~\ref{sec:visual}, and the figures of
the $n=4$ necklace distribution, where, in accordance with the published
data, entropies are measured in bits. We also introduce the notation
\begin{equation}\label{eq:entdef}
  \ent(x) \eqdef -x\,\log x, \hspace{3ex} x\ge 0.
\end{equation}
With this notation $\H(a)=\sum_i\,\ent(p_i)$. The following ``multiplication''
rule holds for arbitrary non-negative $x$ and $y$:
\begin{equation*}
   \ent(xy) = x\,\ent(y) + y\,\ent(x);
\end{equation*}
and the binary entropy function is
\begin{equation*}
   h(x) \eqdef -x\,\log x - (1-x)\log(1-x) = \ent(x)+\ent(1-x).
\end{equation*}
Conditional entropy, mutual information and
conditional mutual information are denoted as
\begin{equation*}\begin{array}{l@{\;}l}
  \H(a\|b) &\eqdef \H(ab)-\H(b),\\
  \I(a,b) &\eqdef \H(a)-\H(a\|b) = \H(b)-\H(b\|a), \\
  \I(a,b\|c) &\eqdef \H(a\|c)-\H(a\|bc) = \H(b\|c)-\H(b\|ac).
\end{array}\end{equation*}
The Ingleton
expression for the four random variables $abcd$ is written as
\begin{equation}\label{eq:ing}
\ing(abcd) \eqdef -\I(a,b)+\I(a,b\|c)+\I(a,b\|d)+\I(c,d),
\end{equation}
which immediately implies the lower bound $-\I(a,b)\le \ing$. 
Using only entropies, the Ingleton expression can be written equivalently as
\begin{align*}
\ing(abcd) &= {-\big(\H(a)}+\H(b)+\H(abc)+\H(abd)+\H(cd)\big) +{} \\
           & {~~~~~~} + \H(ab)+\H(ac)+\H(ad)+\H(bc)+\H(bd).
\end{align*}
The archetypal
example of a distribution with a negative Ingleton value is
the ``ringing bells'' distribution: we have two ropes, $c$ and $d$,
pulled independently. If both are pulled, bell $a$ rings, and if any of them
is pulled, bell $b$ rings. Thus, $c$ and $d$ are independent unbiased
bits (taking the values $0$ and $1$ with equal probability), while
$a=\min\{c,d\}$ and $b=\max\{c,d\}$. If $c$ or $d$ is fixed, then
either $a$ or $b$ is constant; thus
\begin{equation*}
   \I(a,b\|c)=0, ~~~ \I(a,b\|d)=0, ~~~ \I(c,d)=0.
\end{equation*}
Since $a$ and $b$ are not independent, the Ingleton value (\ref{eq:ing}) for
this distribution is negative.

\subsection{The tension region}

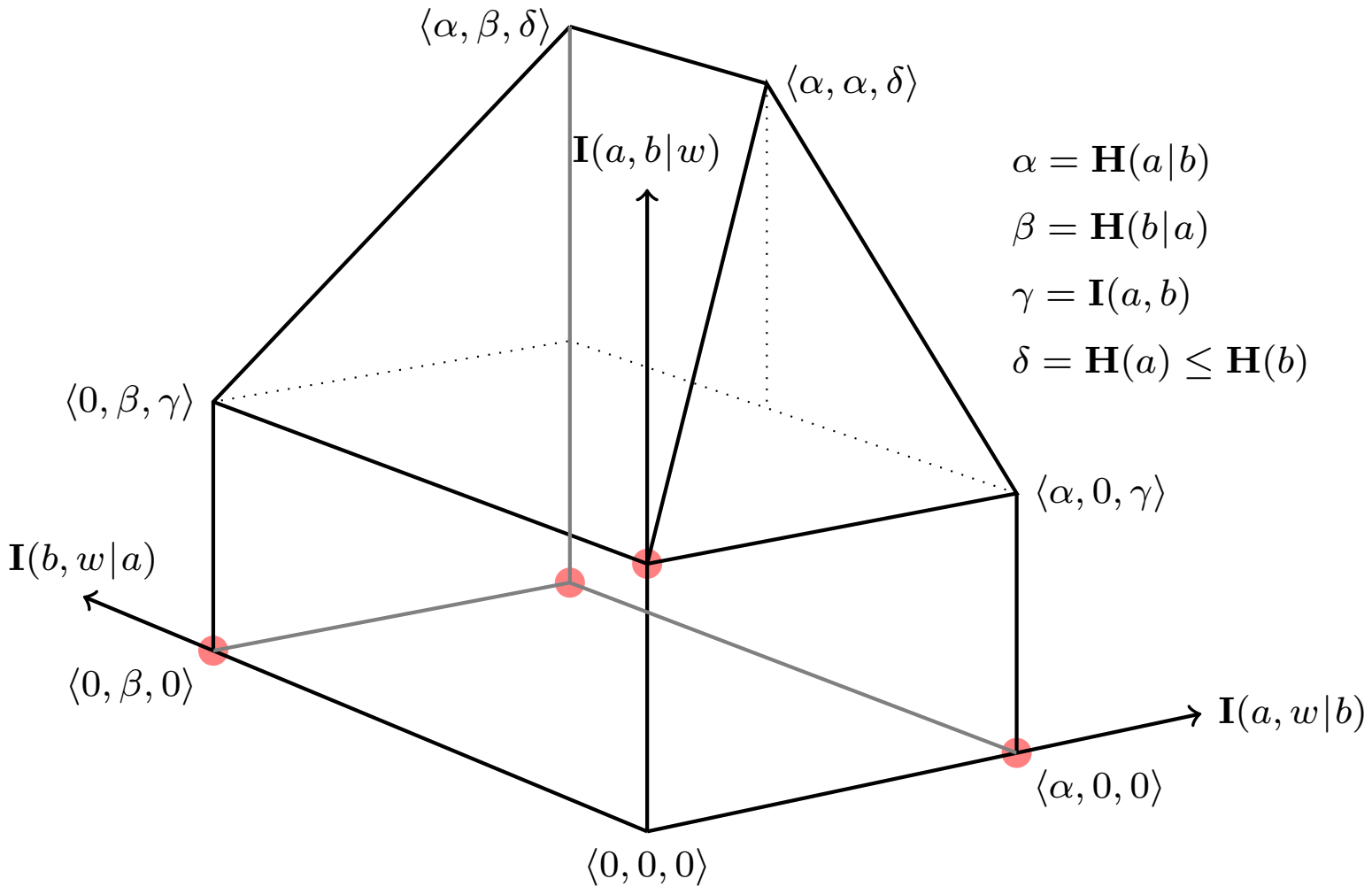
\begin{figure}[!htb]
\centering
\begin{tikzpicture}
\coordinate (X) at (0,0);
\coordinate (F1) at (0,0);
\coordinate (F2) at (2.76100832806827,0.586899563318778);
\coordinate (F3) at (-0.577454706697329,1.85907241659886);
\coordinate (F4) at (-3.24208238707637,1.35075376884422);
\coordinate (F5) at (0,2);
\coordinate (F6) at (2.76100832806827,2.52576419213974);
\coordinate (F7) at (-0.577454706697329,3.66541903986981);
\coordinate (F8) at (-3.24208238707637,3.21005025125628);
\coordinate (F9) at (-0.577454706697329,6.01366965012205);
\coordinate (F10) at (0.894193827632528,5.58723225535489);
\coordinate (F11) at (0.894193827632528,3.16304073918522);
\coordinate (G1) at (1.5*2.76100832806827,1.5*0.586899563318778);
\coordinate (G2) at (1.3*-3.24208238707637,1.3*1.35075376884422);
\begin{scope}[color=red,opacity=0.5]
\filldraw (X) +(F2) circle (3pt);
\filldraw (X) +(F3) circle (3pt);
\filldraw (X) +(F4) circle (3pt);
\filldraw (X) +(F5) circle (3pt);
\end{scope}
\begin{scope}[style=thick]
\draw (X) +(F1)--+(F2)  +(F4)--+(F8)-- +(F9);
\draw (X) +(F4)-- +(F1)  +(F5)-- +(F8);
\draw (X) +(F5)--+(F6)--+(F10)--+(F5);
\draw (X) +(F2)--+(F6) +(F9)--+(F10);
\draw (X) +(F1) -- +(F5);
\end{scope}
\begin{scope}[style=thick,color=gray]
\draw (X) +(F2) -- +(F3)--+(F4);
\draw (X) +(F3) -- +(F9);
\end{scope}
\begin{scope}[style=dotted]
\draw (X) +(F6)--+(F7)--+(F8);
\draw (X) +(F10) -- +(F11);
\end{scope}
\draw[thick,->] (F2)--(G1); \draw (G1) node[right] {\footnotesize$\I(a,w\|b)$};
\draw[thick,->] (F4)--(G2); \draw (G2) node[above] {\footnotesize$\I(b,w\|a)$};
\draw[thick,->] (F5)-- +(0,2.8) node[above] {\footnotesize$\I(a,b\|w)$};
\draw (F1) node[below] {\footnotesize$\<0,0,0\>$};
\draw (F2) node[below right] {\footnotesize$\<\alpha,0,0\>$};
\draw (F6) node[right] {\footnotesize$\<\alpha,0,\gamma\>$};
\draw (F4) node[below left] {\footnotesize$\<0,\beta,0\>$};
\draw (F8) node[left] {\footnotesize$\<0,\beta,\gamma\>$};
\draw (F9) node[left] {\footnotesize$\<\alpha,\beta,\delta\>$};
\draw (F10) node[right] {\footnotesize$\<\alpha,\alpha,\delta\>$};
\begin{scope}[anchor=base]
\draw (2.6,5) node[right]{\footnotesize$\alpha=\H(a\|b)$};
\draw (2.6,4.5) node[right]{\footnotesize$\beta=\H(b\|a)$};
\draw (2.6,4)   node[right]{\footnotesize$\gamma=\I(a,b)$};
\draw (2.6,3.5) node[right]{\footnotesize$\delta=\H(a)\le\H(b)$};
\end{scope}
\end{tikzpicture}
\caption{Shannon outer bound on the tension region. The points marked by red
dots belong to the region.}\label{fig:tension1}
\end{figure}

The tension region of two jointly distributed random variables was
introduced in \cite{tension-tit}.
Fix two such variables $a$ and $b$. The associated
\emph{tension region $\mathcal T=\mathcal T(a,b)$} is the collection of triplets
\begin{equation}\label{eq:Tdef}
\mathcal T(a,b) \eqdef \{\< \I(a,w\|b),\I(b,w\|a),\I(a,b\|w)\> \},
\end{equation}
where $w$ runs over
all finite discrete random variables distributed jointly with $a$ and
$b$. Properties of this region have been investigated in \cite{cs-short};
an affine image of it appears in \cite{Li-Gamal},
and implicitly in \cite{MR-spectral}. The tension region
is a convex and compact subset of the three-dimensional Euclidean
space; thus it is amenable to visualization. Shannon inequalities, such as
\begin{equation*}
  \I(a,b\|w)+\I(a,w\|b) \le \H(a\|b)+\H(a),
\end{equation*}
provide a polyhedral outer bound for $\mathcal T(a,b)$. This Shannon bound
is depicted in Figure~\ref{fig:tension1}. The region $\mathcal T(a,b)$ is a
convex subset of this polytope; the red points belong to $\mathcal T(a,b)$,
and hence so does the whole tetrahedron with these vertices.

The tension region of the independent product of two distributions
extends the Minkowski sum of those of the constituents. Consequently,
for independent copies we have $\mathcal T(a^{m+k},b^{m+k})\supseteq
\mathcal T(a^m,b^m)+\mathcal T(a^k,b^k)$. Let us define
$\mathcal T^*(a,b)$ as the closure (in the geometrical sense) of the union
of the scaled regions (each vector in $\mathcal T(a^n,b^n)$ is divided by
$n$):
\begin{equation*}
   \mathcal T^*(a,b)\eqdef \cl\bigg( \bigcup_{n\ge 1}
   {\textstyle \frac 1n} \mathcal T(a^n,b^n) 
\bigg).
\end{equation*}
Clearly, $\mathcal T(a,b) \subseteq \mathcal T^*(a,b)$, and the same Shannon
outer bound applies to $\mathcal T^*$.
We quote the following results from \cite{tension-tit,tension} or
\cite{cs-short} without
proof.
\begin{Claim}\label{claim:tension-1}
a) The tension region $\mathcal T(a,b)$ is a convex and closed subset of its
Shannon bound. The alphabet size of the auxiliary variable $w$ can be restricted
to at most two more than the product of the alphabet sizes of $a$ and
$b$.

b) $\mathcal T^*(a,b)$ is convex; 
$\mathcal T(a,b)\subseteq \mathcal T^*(a,b)$ and $\mathcal T(a,b) \le
 \mathcal T^*(a,b)$, that is, each point of $\mathcal T^*(a,b)$ is 
coordinatewise above some point of $\mathcal T(a,b)$.
\end{Claim}

For the tension region, $\mathcal T^*(a,b)$ has a relatively simple
description.

\begin{Claim}\label{claim:tension-2}
Referring to Figure \ref{fig:tension1}, $\mathcal T^*(a,b)$ has the same
lower envelope below the triangle with vertices $\<\alpha,0,0\>$,
$\<0,\beta,0\>$
and $\<0,0,\gamma\>$ as $\mathcal T(a,b)$ has; moreover, everything above this
envelope that is not excluded by the Shannon bound is in $\mathcal T^*$.
\end{Claim}
\begin{proof}
Using point b) of Claim \ref{claim:tension-1}, 
it suffices to show that the corner points $\<\alpha,0,\gamma\>$,
$\<0,\beta,\gamma\>$, $\<\alpha,\alpha,\delta\>$ and
$\<\alpha,\beta,\delta\>$ are
in $\mathcal T^*$. To show this, we use the leftover hash lemma (see
\cite{Csiszar.Korner} or \cite{M.twocon}). Take $n$ i.i.d.~copies of
$(a,b,w)$, and let $w'=\tilde h(w^n)$ be a random hash at rate $\tau$. Then
for every subset $K$ of $\{a,b\}$, including the empty set, we have
\begin{equation}\label{eq:Tstar}
   \H(w'\|K^n) = n\cdot\min\{ \tau,\, \H(w\|K) \} + o(n).
\end{equation}
The tension coordinates can be rewritten as
\begin{align*}
   \I(a,w\|b) &= \H(w\|b)- \H(w\|ab), \\
   \I(b,w\|a) &= \H(w\|a) - \H(w\|ab), \\
   \I(a,b\|w) &= \gamma-\H(w)-\H(w\|ab)+\H(w\|a)+\H(w\|b),
\end{align*}
since $\gamma=\I(a,b)$. Let $w$ first be identical to $b$. Then
$\H(w\|b)=\H(w\|ab)=0$, and $\H(w)=\H(b)=\beta+\gamma$. The normalized
triplet for the random variables $(a^n,b^n,w')$ tends to
\begin{equation*}
  \< 0,\min\{\tau,\beta\}, \gamma+\min\{\tau,\beta\}
-\min\{\tau,\beta\m+\gamma\}\>.
\end{equation*}
At $\tau=\beta$ this is $\<0,\beta,\gamma\>$. Choosing $\tau$ to be $\H(b)$, we
get the point $\<0,\beta,0\>$. Similarly, choosing $w$
identical to $a$ and $\tau=\alpha$, we get the point $\<\alpha,0,\gamma\>$;
and with $\tau=\H(a)$ the point $\<\alpha,0,0\>$.

Finally, choose $w$ to be $ab$. The assumption $\H(a)\le \H(b)$ means
$\alpha\le\beta$, and $\delta=\H(a)=\alpha+\gamma$. The normalized triplet
is
\begin{equation*}
\< \min\{\tau,\alpha\},\min\{\tau,\beta\},
  \gamma-\min\{\tau,\alpha\m+\beta\m+\gamma\} +\min\{\tau,\alpha\}
   + \min \{ \tau,\beta\} \>.
\end{equation*}
Now $\tau=\alpha$ gives $\<\alpha,\alpha,\gamma\m+\alpha\>$, $\tau=\beta$ gives
$\<\alpha,\beta,\gamma\m+\alpha\>$, and $\tau=\H(ab)$ gives
$\<\alpha,\beta,0\>$, as required.
\end{proof}

\subsection{The Ingleton region}

The Ingleton region is defined, similarly to the tension region, from the
three terms $\I(a,b\|c)$, $\I(a,b\|d)$, $\I(c,d)$
in the Ingleton expression (\ref{eq:ing}) that involve the
auxiliary variables $c$ and $d$.

\begin{Definition}
The \emph{Ingleton region} $\mathcal W=\mathcal W(a,b)$ is
the closure of the collection of triplets 
\begin{equation}\label{eq:Wdef}
  \mathcal W(a,b) \eqdef \cl \bigl\{\langle\I(a,b\|c),\I(a,b\|d), \I(c,d) \rangle \bigr\},
\end{equation}
as $c$ and $d$ run over all possible discrete random variables
distributed jointly with $a$ and $b$; and
\begin{equation*}
 \mathcal W^*(a,b) \eqdef \cl\bigg(\bigcup_{n\ge 1}
      {\textstyle\frac 1n}\mathcal W(a^n,b^n) \bigg).
\end{equation*}
\end{Definition}

As for the tension region, $\mathcal W^*\mkern-1mu(a,b)$ is defined as
the closure of the union of the scaled sets $(1/n)\mathcal W(a^n,b^n)$ by
``stabilizing,'' or ``tensorizing,'' the distribution. The Ingleton
region is not necessarily convex, which adds further technical difficulties.

Recall that $h(\lambda)$ is the binary entropy function
\begin{equation*}
  h(\lambda) = -\lambda\log\lambda - (1-\lambda)\log(1-\lambda) =
\ent(\lambda) + \ent(1-\lambda).
\end{equation*}

\begin{Claim}\label{claim:w1}
Let $r=\I(a,b)$ and $\mathcal W=\mathcal W(a,b)$. Then
\begin{itemize}
\item[a)] If $\<x,y,z\>\in\W$ and $z'\ge z$, then
$\<x,y,z'\>\in \W$.
\item[b)] $\<0,0,r\>\in\W$, $\<r,r,0\>\in\W$;
if $\<x,y,z\>\in\mathcal W$, then $\<y,x,z\>\in\W$.
\item[c)] If $\<x,y,z\>\in\W$, then so is the closed segment
with endpoints $\<x,y,z\>$ and $\<x,r,0\>$.
\item[d)] $\W=(\W+(\R^{\ge0})^3) \cap ([0,r]\times[0,r]\times \R^{\ge0})$.
\item[e)] Suppose $0\le\lambda\le 1$.
If both $\<x,y,z\>$ and $\<x',y',z'\>$ are in $\W$, then so is
\begin{equation*}
   \lambda\<x,y,z\>+(1\m-\lambda)\<x',y',z'\>+\<0,0,h(\lambda)\>.
\end{equation*}
\end{itemize}
\end{Claim}

\begin{proof}
{\textit a)} Add an independent random variable with entropy $z'\m-z$ to both $c$
and $d$.

{\textit b)} Let $c=a$ and $d=b$; then $\I(a,b\|c)=\I(a,b\|d)=0$. Choosing $c$ and
$d$ to be independent of $a$ and $b$ and of each other gives the triplet
$\<r,r,0\>$. Finally, $\mathcal W$ is clearly symmetric under swapping $x$
and $y$.

{\textit c)} Suppose that $\<x,y,z\>$ is provided by the random variables $c$ and $d$.
Replace $d$ by another variable independent of $a$, $b$ and $c$; this
gives $\<x,r,0\>\in\mathcal W$; that is, the other endpoint of the segment
is also in $\W$. Assume that the
distribution $abcd_1$ provides the triplet $\<x,y_1,z_1\>$, and the
distribution $abcd_2$ provides the triplet $\<x,y_2,z_2\>$. Define
$abcd$ as follows. For each value of $abc$, choose $d_1$ with probability
$\lambda$ and choose $d_2$ with probability $1-\lambda$, where $d_1$ and
$d_2$ take their values from disjoint alphabets. Then,
for any subset $K$ of $abc$, we have
\begin{equation}\label{eq:claim1}
   \H(Kd) = \lambda\H(Kd_1)+(1-\lambda)\H(Kd_2)+h(\lambda).
\end{equation}
Therefore, $abcd$ provides the triplet
$\lambda \<x,y_1,z_1\> + (1\m-\lambda)\<x,y_2,z_2\>$, which implies the claim.

{\textit d)} This is immediate from a) and c).

{\textit e)} Suppose that the triplets are provided by the distributions $abcd$
and $abc'd'$, respectively. Define $abc''d''$ so that for fixed $ab$,
$cd$ is chosen with probability $\lambda$, and $c'd'$ is chosen with
probability $1-\lambda$ (again using disjoint alphabets). The terms
$h(\lambda)$ in addition to
the linear combination, as in (\ref{eq:claim1}), cancel in $\I(a,b\|c'')$
and $\I(a,b\|d'')$, and provide the indicated correction for the last
value $\I(c'',d'')$.
\end{proof}

If $\I(a,b)=0$, then both the Ingleton region and its stabilized version
reduce to the non-negative part of the $z$-axis: $\mathcal W(a,b)=\mathcal
W^*(a,b) = \{ \<0,0,z\> : z\ge 0 \}$. In the rest of the paper we assume that
$r=\I(a,b)$ is strictly positive.

\begin{Definition}\label{def:zdef}
For $0\le x,y\le r=\I(a,b)$ define 
\begin{equation}\label{eq:zdef1}
z(x,y)\eqdef \inf \, \{ z: \<x,y,z\>\in \W \}
\end{equation}
as the lower envelope of the Ingleton region $\W$.
\end{Definition}

According to Claim \ref{claim:w1}, this envelope sits in the cube with edge
length $r=\I(a,b)$ whose opposite corners are $\<0,0,r\>$ and $\<r,r,0\>$. The
function $z(x,y)$ is non-increasing in both the $x$ and $y$ directions;
therefore, the lower envelope can be defined equivalently as
\begin{equation}\label{eq:zdef2}
  z(x,y) = \inf\, \{\I(c,d): \I(a,b\|c)\le x, \;\I(a,b\|d)\le y \},
  \qquad (x,y)\in [0,r]^2.
\end{equation}

Strictly speaking, the right-hand side of (\ref{eq:zdef2}) is computed
without the closure in (\ref{eq:Wdef}). It is always an upper bound on
$z(x,y)$, and since the estimates below hold for it as well, the two values
coincide on $(0,r]^2$.

\begin{Claim}\label{claim:w2}
Let $r=\I(a,b)>0$ and $M=\min\{ \H(a),\H(b) \}$. The function $z(x,y)$ is
symmetric in $x$ and $y$, and it vanishes whenever $x=r$ or $y=r$. Additionally,
for $0\le\lambda,\mu\le 1$ the following inequalities hold, together with
those obtained by exchanging the roles of $x$ and $y$:
\begin{align}
 & z\big(\lambda x+(1\m-\lambda)r, \mu y+(1\m-\mu)r\big) \le
           \lambda\mu\,z(x,y),\label{eq:w2-1} \\
 & z(x,\lambda y) \le \lambda\,z(x,y)+(1\m-\lambda)M.\label{eq:w2-2}
\end{align}
\end{Claim}
\begin{proof}
To see that the region $\mathcal W$ is symmetric in the first two 
coordinates, swap $c$ and $d$. The claim $z(x,r)=0$ for every $0\le x\le r$
follows from point c) of Claim \ref{claim:w1}. 
To get (\ref{eq:w2-1}), apply point c) of Claim \ref{claim:w1} twice.
Finally, (\ref{eq:w2-2}) follows from (\ref{eq:claim1}) by fixing $c$, and
letting $d_2$ be either $a$ or $b$ (whose entropy equals $M$) so that
$z_2=\I(c,d_2)\le\H(d_2)=M$.
\end{proof}

Claim \ref{claim:w2} has some immediate consequences.
\begin{itemize}
\item $z(x,y)/((r-x)(r-y))$ is non-increasing in both $x$ and $y$.
\item Hence $z(x,y)\le z(0,0)(r-x)(r-y)/r^2 \le (r-x)(r-y)/r$.
\item The Dini derivatives satisfy
\begin{equation*}
   -\frac{M-z}{x} \le \frac{\partial z}{\partial x} \le -\frac{z}{r-x},
\end{equation*}
and likewise in $y$. Thus $z$ is strictly decreasing in each variable whenever
$z>0$.
\item $z$ is locally Lipschitz on $(0,r]^2$:
\begin{equation*}
  | z(x_1,y_1)-z(x_2,y_2)| \le M\bigg(
        \frac{|x_1-x_2|}{\min\{x_1,x_2\}} + 
        \frac{|y_1-y_2|}{\min\{y_1,y_2\}} \bigg).
\end{equation*}
\item $z$ is continuous on $(0,r]^2$; it is also locally Lipschitz along the axes
themselves, thus continuous at the positive points of the axes along the axes.
\item $z$ is continuous on the whole square $[0,r]^2$, including the
axes and the origin.
\end{itemize}

To see the last item, observe first that, as $\W$ is closed, the infimum in
(\ref{eq:zdef1}) is attained, and $z$ is lower semicontinuous: if
$(x_k,y_k)\to(x,y)$ and $z(x_k,y_k)\to L$, then $\<x,y,L\>\in\W$, whence
$z(x,y)\le L$. For upper semicontinuity at $(x_0,y_0)$, let $(x,y)$ be close
to it. If $x<x_0$ (thus $x_0>0$), then (\ref{eq:w2-2}) with the roles of $x$
and $y$ exchanged gives $z(x,y)\le z(x_0,y)+(1-x/x_0)M$; the same applies to
$y$ when $y<y_0$, while $z$ is non-increasing in both coordinates. Therefore
$\limsup z(x,y)\le z(x_0,y_0)$. We emphasize that continuity at the axes is
a consequence of taking the closure in (\ref{eq:Wdef}). For the infimum on
the right-hand side of (\ref{eq:zdef2}), taken over actual distributions,
a jump at the axes cannot be excluded: we do not know whether $z(x,0)$ can
be approached by distributions with $\I(a,b\|d)=0$ exactly.

Our numerical experiments indicated that the surface $z(x,y)$ might have
creases: it is locally Lipschitz but not differentiable at some points. The
surface need not be convex or concave even in the $x$ or $y$ direction.
Along the $x=0$ and $y=0$ axes, the Lipschitz constant $M/x$ blows up; we
observed slopes of order $\log(1/x)$ there. A heuristic
explanation of the logarithmic slopes is given in
Section~\ref{subsec:why}.

\subsection{The stabilized envelope}

Define $z^*(x,y)$ as the lower envelope of the stabilized Ingleton region:
\begin{equation}
   z^*(x,y) \eqdef \inf\,\{ z: \<x,y,z\>\in \W^*(a,b) \}.
\end{equation}
The main result of this section, Theorem~\ref{thm:wstar-convex}, states that
this function is convex; we then list some properties that $z^*$ inherits
from $z(x,y)$.

\begin{Theorem}\label{thm:wstar-convex}
The lower envelope $z^*\!(x,y)$ of $\mathcal W^*$ is convex.
\end{Theorem}
\begin{proof}
Let $p$ and $q$ be points of the lower envelope $z^*$, and let $0<\lambda
<1$. It suffices to show that, for each $\eps>0$, there is a $k\ge
1$ and a point $t\in (1/k)\W(a^k,b^k)$ such that
\begin{equation}\label{eq:thm1b}
  \bigl| (\lambda p+(1-\lambda)q ) - t \bigr| < \eps.
\end{equation}
Since $p\in \W^*(a,b)$, there is an $n\ge 1$ and $p_n\in(1/n)\W(a^n,b^n)$ such that
$|p-p_n|<\eps/2$. Similarly, $|q-q_m|<\eps/2$ for some $m\ge 1$ and $q_m\in
(1/m)\W(a^m,b^m)$. Then
\begin{equation}\label{eq:thm1a}
   \bigl|(\lambda p_n+(1-\lambda)q_m)-(\lambda p + (1-\lambda)q) \bigr|<
\eps/2,
\end{equation}
and, for each common multiple $k$ of $n$ and $m$,
\begin{equation*}
    p_n,\, q_m \in \frac1k\W(a^k,b^k).
\end{equation*}
Therefore, Claim \ref{claim:w1}(e) applied to $\W(a^k,b^k)$ gives the point $t$
\begin{equation*}
 t = \lambda\,p_n + (1-\lambda)q_m + \<0,0,\frac{h(\lambda)}k\> \in \frac
1k\W(a^k,b^k).
\end{equation*}
Choosing $k> 2/\eps$, the distance between $t$ and $\lambda\,p_n+(1-\lambda)
q_m$ is at most $h(\lambda)/k \le \eps/2$. By the triangle inequality $t$
is closer to $\lambda\,p+(1-\lambda)q$ than $\eps/2+\eps/2=\eps$, concluding the
proof.
\end{proof}

By passing to the limit, one sees that the statements of
Claim~\ref{claim:w2}, as well as the consequences listed after it, remain
true for $z^*$. In particular, $z^*$ is locally
Lipschitz on $(0,r]^2$, strictly decreasing in both variables where
positive, and $z^*\!(x,y)\le (r-x)(r-y)/r$. Also, $z^* \le \conv(z)$ since
$z^*$ is convex and is below $z$.

\subsection{Ingleton score, entanglement and Ingleton
entanglement}\label{subsec:ening}

The ``entanglement'' of the random variable pair $(a,b)$, attributed in
\cite{MR-beyond} to A.~Shen, is the lowest point, in the $\<1,1,1\>$ direction, of 
its tension region:
\begin{align*}
  \Et(a,b) &\eqdef \min\{ x+y+z:\; \<x,y,z\>\in\mathcal T(a,b) \} \\
          & = \inf\nolimits_w \{ \I(a,w\|b)+\I(b,w\|a)+\I(a,b\|w) \}.
\end{align*}
This value can be interpreted as a measure of the extent to which the mutual
information between $a$ and $b$ can be extracted. The value $\Et(a,b)=0$ corresponds
to the case when the mutual information is completely extractable, that is,
$(a,b)$ satisfies the G\'acs--K\"orner condition (see \cite{Csiszar.Korner}).

The \emph{Ingleton entanglement} of $(a,b)$ is the lowest point, in the $\<1,1,1\>$
direction, of its Ingleton region:
\begin{align*}
  \ingsc(a,b) &\eqdef \inf \{ x\m+y\m+z:\,\<x,y,z\>\in \mathcal W(a,b) \} \\
    &=  \inf\nolimits_{c,d} \{ 
          \I(a,b\|c)+\I(a,b\|d)+\I(c,d) \}.
\end{align*}
Relative to the scaling factor $\I(a,b)$, the larger the ``belly'' of the
Ingleton region $\mathcal W$, the lower its Ingleton entanglement.

The \emph{Ingleton score} of the pair $(a,b)$ is the infimum of the
attainable Ingleton values $\ing(abcd)$. This score equals $-\I(a,b)+
\ingsc(a,b)$. Unlike the
normalized Ingleton score of a single distribution mentioned in the
Introduction, this value is not normalized, and it depends only on the pair
$(a,b)$. The entropy inequality of
Makarychev, Makarychev, Romashchenko and Vereshchagin (MMRV) \cite{MMRV}
gives the following ``uncertainty relation'' between the entanglement and
the Ingleton entanglement:
\begin{equation}\label{eq:en-in}
   \Et(a,b) + \ingsc(a,b) \ge \I(a,b).
\end{equation}
It is an intriguing open problem to characterize the distributions for which
equality holds, that is, for which the gap is the smallest possible. In general,
determining how large the gap is exactly, or even approximately, for some
concrete $(a,b)$ distribution seems to be extremely hard.


\section{The necklace distributions}\label{sec:necklace}

\begin{figure}[htb]
\begin{equation*}\begin{array}{r|cccc}
  & a{=}0 & a{=}1 & a{=}2 & a{=}3 \\
  \hline
b{=}0 &  1/8 &  &  &  1/8 \\
b{=}1 &  1/8 & 1/8 & &    \\
b{=}2 & & 1/8 & 1/8 &      \\
b{=}3 & & & 1/8 & 1/8
\end{array}\def\ss{\scriptstyle}\begin{tikzpicture}
\useasboundingbox (-2.3,0) rectangle (1.3,1.1);
\coordinate (a0) at (1,-0.4142);
\coordinate (b0) at (1,0.4142);
\coordinate (a1) at (0.4142,1);
\coordinate (b1) at (-0.4142,1);
\coordinate (a2) at (-1,0.4142);
\coordinate (b2) at (-1,-0.4142);
\coordinate (a3) at (-0.4142,-1);
\coordinate (b3) at (0.4142,-1);
\draw (a0)--(b0)--(a1)--(b1)--(a2)--(b2)--(a3)--(b3)--cycle;
\filldraw (a0) circle(3pt) (a1) circle(3pt) (a2) circle(3pt) (a3) circle(3pt);
\draw[fill=white]  (b0) circle(3pt) (b1) circle(3pt) (b2) circle(3pt) (b3) circle(3pt);
\draw (a0)+(0.1,0) node[right] {$\ss b{=}0$};
\draw (b0)+(0.1,0) node[right] {$\ss a{=}0$};
\draw (a1) node[above right] {$\ss b{=}1$};
\draw (b1) node[above left] {$\ss a{=}1$};
\draw (a2)+(-0.1,0) node[left] {$\ss b{=}2$};
\draw (b2)+(-0.1,0) node[left] {$\ss a{=}2$};
\draw (a3) node[below left] {$\ss b{=}3$};
\draw (b3) node[below right] {$\ss a{=}3$};
\end{tikzpicture}\end{equation*}
\caption{Probability table and graph representation of the $n=4$ necklace
distribution.}\label{fig:necklace-4}
\end{figure}
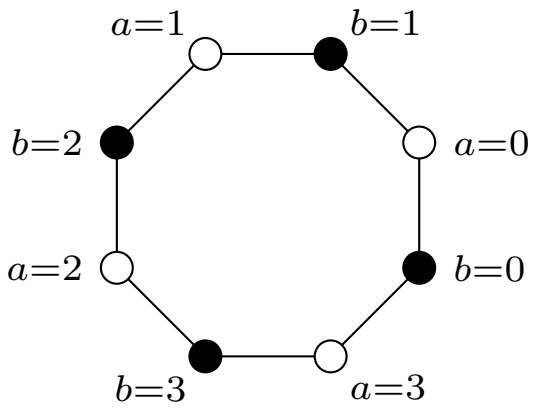

Our main goal was to approximate the Ingleton region numerically for an
interesting, albeit simple, $(a,b)$ distribution. We chose the
\emph{necklace distribution}. Both $a$ and $b$ take integer values from $0$
to $n-1$, inclusive, so that either $a=b$ or $a+1=b$ modulo $n$, written as
$a+1 \een b$. All of these $2n$ events have the same probability. The
values of $a$ and $b$ can be taken as alternate beads of a necklace so that neighbors
occur in the positive probability events. Thus each of the $2n$ neighboring
pairs is chosen with equal probability, and the chosen pair determines the
values of $a$ and $b$. The same distribution can be defined using graph language: $a$
and $b$ are the vertices of a biregular bipartite graph where each class contains
$n$ elements, and each vertex is connected to exactly two vertices on
the other side, and the graph has a single component. Hence
the graph is a $2n$-cycle. Each of its $2n$ edges is chosen with
equal probability; the values of $a$ and $b$ are the endpoints of the chosen
edge. Since each vertex has the same degree and each edge has the same
probability, both $a$ and $b$ are uniform, and $ab$ is uniform on its
support. Thus
\begin{equation*}
   \H(a)=\H(b)=\log n, ~~\mbox{ and } ~~ \H(ab)=\log(2n),
\end{equation*}
and then $\I(a,b)=\log(n/2)$. We remark that limit properties of
distributions based on biregular bipartite graphs are investigated in
\cite{MR-beyond}. Our initial research revealed significant structural
differences between necklace distributions with odd and even $n$. We decided to take the simpler, even case. For $n=2$, $a$ and $b$
are independent, making the Ingleton region trivial. In the probability
table of Figure \ref{fig:necklace-4} for the $n=4$ necklace distribution, entries
with zero probability have been left empty.

The Ingleton region $\mathcal W$ of the necklace distributions has the
maximal height $r=\I(a,b)$ for every $n$. There are distributions where 
this height is strictly smaller (see Section~\ref{sec:examples}).

\begin{Claim}\label{claim:n-l-h}
Let $(a,b)$ be the necklace distribution on $n+n$ elements. Then
$z(0,0)=r$.
\end{Claim}
\begin{proof}
Since $z(0,0)\le r$ by point b) of Claim \ref{claim:w1}, it suffices to show
that if $\I(a,b\|c)=\I(a,b\|d)=0$, then $\I(c,d)$ is at least $r=\I(a,b)$.
Let the binary random variable $X$ be $X=0$ if $a=b$, and $X=1$ if
$a+1\een b$. Since $\I(a,b\|c)=0$, $a$ and $b$ are independent when
conditioned on an arbitrary value $\gamma$ of $c$. Thus for a fixed $\gamma$ either
$a$ is constant, or $b$ is constant, and $ab$ takes at most two consecutive
possibilities with positive probability. Therefore,
$\H(ab\|c=\gamma) = \H(X\|c=\gamma)$, which implies $\H(ab\|c)=\H(X\|c) \le
\log 2$ since $X$ is binary. By similar reasoning, $\H(ab\|d)\le\log 2$.
Now,
\begin{align*}
 \I(c,d) &= \H(ab)-\H(ab\|c)-\H(ab\|d) + \H(ab\|cd)+\I(c,d\|ab) \\
         &\ge \H(ab)-2\log 2.
\end{align*}
In our case $\H(a)=\H(b)=\log n$ and $\H(ab)=\log(2n)$, giving
\begin{equation*}
  \I(c,d) \ge \log(n/2) = \I(a,b) = r,
\end{equation*}
as required.

Because of the closure in (\ref{eq:Wdef}), we also need an approximate
version of this argument. Let $\Delta$ be the set of distributions $\pi$ on
the $2n$ positive-probability pairs $(a,b)$, and for $\eps\ge0$ let
$$
  g(\eps)=\max\,\{\H_\pi(ab)-\H_\pi(X):\;\pi\in\Delta,\;
     \I_\pi(a,b)\le\eps\}.
$$
We have seen that $\I_\pi(a,b)=0$ implies $\H_\pi(ab)=\H_\pi(X)$; since
$\Delta$ is compact and all quantities are continuous, $g(\eps)\to0$ as
$\eps\to0$, and the same holds for the least concave majorant $\hat g$ of
$g$. Applying this to the conditional distributions of $ab$ given $c=\gamma$
and using Jensen's inequality, $\H(ab\|c)-\H(X\|c)\le\hat g(\I(a,b\|c))$.
Thus if $\I(a,b\|c)\le\eps$ and $\I(a,b\|d)\le\eps$, then
$\I(c,d)\ge r-2\hat g(\eps)$, which gives $z(0,0)\ge r$.
\end{proof}


\section{Gradient descent}\label{sec:gradient}

The first images of the Ingleton region for the $n=4$ necklace distribution
were produced by the gradient descent program described next.

We used the Keras software library \cite{keras} with the TensorFlow
\cite{tensorflow} backend to implement the minimization via
gradient descent.
The main use of Keras is to define and train artificial neural networks,
but its flexibility means that it can be used for other purposes as well.

Nevertheless, in our implementation the main Keras concepts, borrowed from neural networks, remain.
A \emph{model} in Keras defines a computation graph that maps an input tensor
to an output tensor. The nodes in the computation graph are \emph{layers,} some of which have
trainable parameters.

The model is completed by a loss function and an optimizer that make adjusting the
trainable parameters possible via backpropagation \cite{backprop}.
The loss function produces a scalar value from the output tensor and a target tensor;
the aim of the training is to minimize this loss.
The optimizer can be chosen from a small set of optimizers, which employ various
known techniques to make gradient descent more stable, less volatile, etc.
After some trial and error, the Adam optimizer \cite{adamopt} proved the best
choice for our purposes.

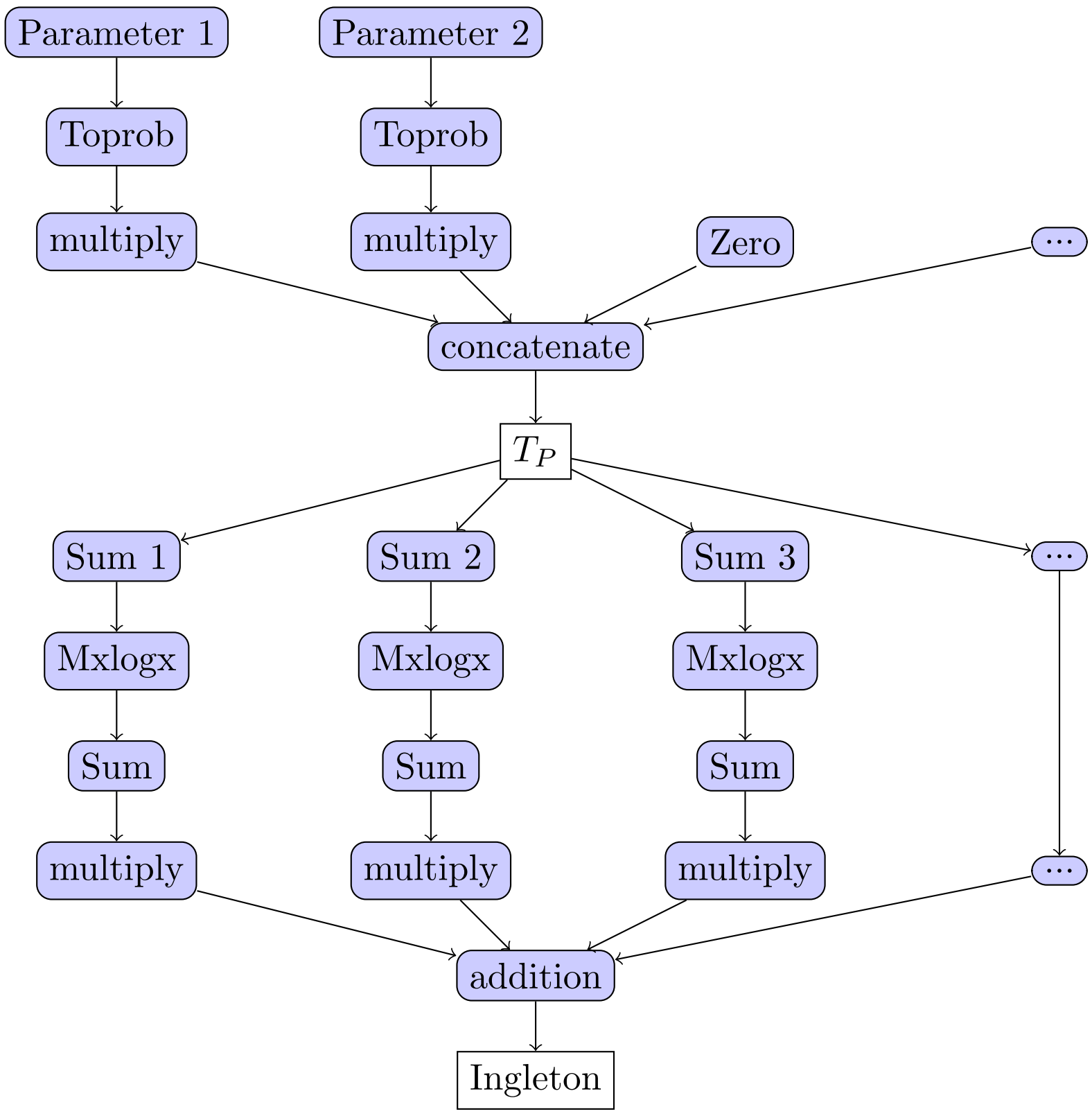
\begin{figure}[!ht]
\centering
\begin{tikzpicture}
\node[rectangle, draw, rounded corners, fill=blue!20] (P1)  at (0,10) {Parameter 1};
\node[rectangle, draw, rounded corners, fill=blue!20] (TP1) at (0,9) {Toprob};
\node[rectangle, draw, rounded corners, fill=blue!20] (mult1) at (0,8) {multiply};

\node[rectangle, draw, rounded corners, fill=blue!20] (P2) at (3,10) {Parameter 2};
\node[rectangle, draw, rounded corners, fill=blue!20] (TP2) at (3,9) {Toprob};
\node[rectangle, draw, rounded corners, fill=blue!20] (mult2) at (3,8) {multiply};

\node[rectangle, draw, rounded corners, fill=blue!20] (Z1) at (6,8) {Zero};

\node[rectangle, draw, rounded corners, fill=blue!20] (more1) at (9,8) {...};

\node[rectangle, draw, rounded corners, fill=blue!20] (concat) at (4,7) {concatenate};
\node[rectangle, draw] (full) at (4,6) {$T_P$};

\node[rectangle, draw, rounded corners, fill=blue!20] (sum1a)  at (0,5) {Sum 1};
\node[rectangle, draw, rounded corners, fill=blue!20] (mx1) at (0,4) {Mxlogx};
\node[rectangle, draw, rounded corners, fill=blue!20] (sum1b) at (0,3) {Sum};
\node[rectangle, draw, rounded corners, fill=blue!20] (mult1b) at (0,2) {multiply};

\node[rectangle, draw, rounded corners, fill=blue!20] (sum2a)  at (3,5) {Sum 2};
\node[rectangle, draw, rounded corners, fill=blue!20] (mx2) at (3,4) {Mxlogx};
\node[rectangle, draw, rounded corners, fill=blue!20] (sum2b) at (3,3) {Sum};
\node[rectangle, draw, rounded corners, fill=blue!20] (mult2b) at (3,2) {multiply};

\node[rectangle, draw, rounded corners, fill=blue!20] (sum3a)  at (6,5) {Sum 3};
\node[rectangle, draw, rounded corners, fill=blue!20] (mx3) at (6,4) {Mxlogx};
\node[rectangle, draw, rounded corners, fill=blue!20] (sum3b) at (6,3) {Sum};
\node[rectangle, draw, rounded corners, fill=blue!20] (mult3b) at (6,2) {multiply};

\node[rectangle, draw, rounded corners, fill=blue!20] (more2a) at (9,5) {...};
\node[rectangle, draw, rounded corners, fill=blue!20] (more2b) at (9,2) {...};

\node[rectangle, draw, rounded corners, fill=blue!20] (addition) at (4,1) {addition};
\node[rectangle, draw] (res) at (4,0) {Ingleton};

\draw[->] (P1) -- (TP1);
\draw[->] (TP1) -- (mult1);
\draw[->] (mult1) -- (concat);

\draw[->] (P2) -- (TP2);
\draw[->] (TP2) -- (mult2);
\draw[->] (mult2) -- (concat);

\draw[->] (Z1) -- (concat);
\draw[->] (more1) -- (concat);
\draw[->] (concat) -- (full);

\draw[->] (full) -- (sum1a);
\draw[->] (sum1a) -- (mx1);
\draw[->] (mx1) -- (sum1b);
\draw[->] (sum1b) -- (mult1b);
\draw[->] (mult1b) -- (addition);

\draw[->] (full) -- (sum2a);
\draw[->] (sum2a) -- (mx2);
\draw[->] (mx2) -- (sum2b);
\draw[->] (sum2b) -- (mult2b);
\draw[->] (mult2b) -- (addition);

\draw[->] (full) -- (sum3a);
\draw[->] (sum3a) -- (mx3);
\draw[->] (mx3) -- (sum3b);
\draw[->] (sum3b) -- (mult3b);
\draw[->] (mult3b) -- (addition);

\draw[->] (full) -- (more2a);
\draw[->] (more2a) -- (more2b);
\draw[->] (more2b) -- (addition);

\draw[->] (addition) -- (res);

\end{tikzpicture}
\caption{Keras model for optimizing the Ingleton value.}\label{fig:keras}
\end{figure}

The model employs a number of custom-built layers to minimize the required function, and
has the structure sketched in Figure \ref{fig:keras}.

The random variables
$a$, $b$, $c$, $d$ take $n_a$, $n_b$, $n_c$, $n_d$ possible values, and
their joint distribution is written as the conditionals
\begin{equation*}
  \Prob(a,b,c,d) = p(a,b)\,q(c,d\|a,b)
\end{equation*}
for each cell with $p(a,b)>0$. The conditional distribution
$q(\cdot\,\|a,b)$ comes from a ParameterLayer followed by a ToprobLayer, while
cells with $p(a,b)=0$ get a ZeroLayer; thus every distribution visited during the
training has the prescribed marginal on $(a,b)$. In more detail,
assume that the probability tensor has the shape $(n_a,n_b,n_c,n_d)$. For every pair $a,b$,
their overall probability, and hence the sum of the corresponding probabilities, is fixed.
Whenever it is zero, we take a custom ZeroLayer that always returns a zero-filled tensor of shape $(n_c,n_d)$.
When the conditional probability is not zero, we take an instance of the custom ParameterLayer, which
has $n_c\times n_d$ trainable parameters and simply returns them. At the beginning of the training,
the parameters are initialized from a uniform distribution. They are then passed through
the custom ToprobLayer, which normalizes the incoming $T$ tensor to turn the values into valid probabilities
using
\begin{align}
T'_{i,j} &= T_{i,j} - \min(0, \min_{k,l}(T_{k,l})) + \epsilon \\
T^{prob}_{i,j} &= \frac{T'_{i,j}}{\sum_{k,l}(T'_{k,l})},
\end{align}
where $\epsilon$ was chosen to be $10^{-10}$.
The resulting probabilities are then multiplied by the overall probability at $a,b$,
and tensors of shape $(n_c,n_d)$ are merged into the complete probability tensor $T_P$
of shape $(n_a,n_b,n_c,n_d)$.

Notice that to get the marginal probabilities that make up the entropies in the Ingleton expression,
we simply need to sum the probabilities in $T_P$ along certain dimensions, a common operation
in the NumPy or Keras software libraries. The custom SumLayer wraps this low-level operation.
For every entropy, $T_P$ is passed through a differently configured SumLayer,
followed by another custom MxlogxLayer, which calculates $-x\log(x)$ for every element in the tensor,
then another SumLayer to get the scalar entropy value. These are then added together with
the appropriate factors to get the required output
\begin{equation*}
  \<x,y,z\> = \<\I(a,b\|c), \I(a,b\|d), \I(c,d) \>.
\end{equation*}

The low-level operations used by the custom layers automatically supply a method for calculating the partial derivatives with respect
to their inputs, as required for backpropagation. For the custom MxlogxLayer, we directly specified the derivative for
better numerical stability.

Keras also requires an extra dimension (for batching) for easy compatibility with existing tools, and
an input tensor, which is ignored in the computation graph. Initially,
the target was set to $-100$, the loss function was
chosen to be the mean absolute error, and the optimizer to be the Adam optimizer, with default parameters and starting
learning rate.

An epoch was chosen to be $2000$ steps, and a custom training callback stopped the training
when the absolute change in the loss had been less than $3\times 10^{-7}$ for at least $5$ consecutive epochs.
This phase minimized the coordinate sum only.
The computations were run on an Intel i7-4790 CPU, without a GPU.

\begin{figure}[ht]
\centering
\includegraphics[width=0.95\textwidth]{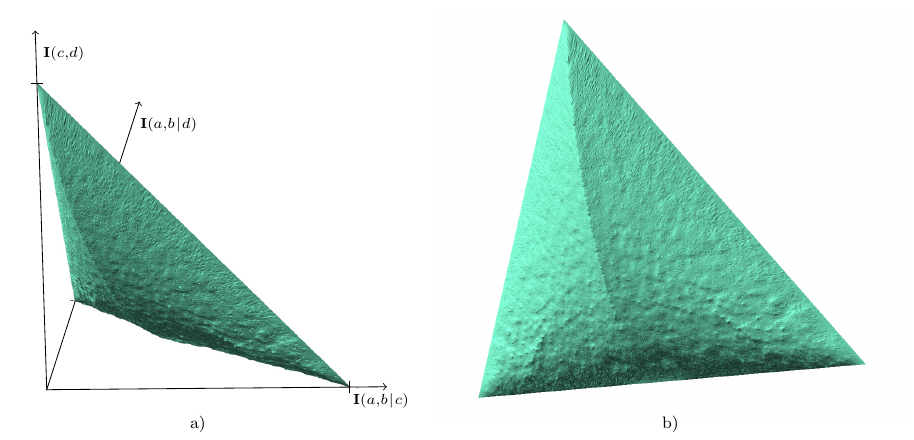}
\caption{Lower envelope of the $n=4$ necklace distribution generated by
gradient descent approximation.}\label{fig:origW-4}
\end{figure}

Points of the lower envelope $z(x,y)$ are generated as follows.
A target point is chosen at random, slightly below the assumed surface,
and gradient descent pulls the triple $(x,y,z)$ toward it.
Once the target is reached, the probabilities and the targets are changed
slightly several
times, which gives a small cloud of several hundred points around it.
The points collected this way are then processed using the following steps.
\begin{enumerate}
\item Points with $x>\log(n/2)$ or $y>\log(n/2)$ are discarded, as in that
  range $z(x,y)=0$.
\item If two points $p=(x_1,y_1,z_1)$ and $q=(x_2,y_2,z_2)$ satisfy
  $x_1\ge x_2$, $y_1\ge y_2$ and $z_1\ge z_2$, then $p$ is discarded.
\item The coordinates are rounded to three decimal digits; duplicate
  points are removed.
\item The remaining points are projected along the vector $(1,1,1)$ onto
  the plane $x+y+z=0$, using $(x-z,\,y-z)$ as coordinates in the plane.
\item The Delaunay triangulation of the projected points is computed. Each
  triangle, taken on the corresponding original points in space, is a face
  of the surface.
\end{enumerate}
Additionally, the midpoints of longer surface edges, moved slightly
toward the origin, are used as new targets for the gradient descent, so
that the surface is filled in where the points are sparse. Figure
\ref{fig:origW-4} shows the result. Individual points obtained by gradient
descent are indeed in $\mathcal W(a,b)$, as they were generated from an
actual distribution; the triangular faces connecting these points are not
necessarily there.
The values computed later by the dedicated optimization of
Section~\ref{sec:optim} form a much smoother surface (Figure~\ref{fig:w401K});
thus the roughness here comes from the gradient descent procedure rather
than from the Ingleton region itself. It may be caused by the many local
minima of the problem (see Section~\ref{subsec:why}), but sparse sampling,
the stopping rule of the training and the triangulation may also
contribute.

\section{Dedicated optimization}\label{sec:optim}

When the alphabet sizes of the auxiliary variables $c$ and $d$ are fixed,
determining the value of the lower envelope $z(x,y)$ of the Ingleton region
$\mathcal W(a,b)$ is a well-defined optimization problem. The variables are
the non-negative weights of the atoms of the $abcd$ distribution. There are
two types of constraints. The first set expresses that the marginal
distribution on $(a,b)$ is the given one: the sums of certain sets of
variables equal some constant values. The other set contains two non-linear
constraints: $\I(a,b\|c)\le x$ and $\I(a,b\|d)\le y$ (see
(\ref{eq:zdef2})). Finally, the function to be minimized is $\I(c,d)$.
Unfortunately, due to the entropy terms in the constraints and in the objective
function, standard textbook methods do not apply directly. This section
contains a general description of the minimization problem, the main
hurdles, some of the techniques that were used in the optimization
software and the result obtained for the $n=4$ necklace distribution.

In this section we use $[m]=\{1,\dots,m\}$ for a natural number $m\ge 1$,
and for a vector $p\in\R^m$ and a set $S\subseteq [m]$ we write
\begin{equation*}
    p_S \eqdef \sum_{i\in S}\, p_i, \qquad p_\emptyset=0.
\end{equation*}
(The letter $n$ is reserved for the size of the necklace.) Moreover, let
$\eta(t)=t\,\log t=-\ent(t)$, $\eta(0)=0$. This function is continuous on
$[0,\infty)$, strictly convex, real-analytic on $(0,\infty)$, and
\begin{equation*}
  \eta'(t) = 1+\log t, \qquad \eta''(t)=\frac1t, \qquad
   \eta'(0^+)=-\infty.
\end{equation*}
Let $\{T_j:j\in[\ell]\}$ be a partition of $[m]$ into non-empty index sets
$T_j$, and let $\tau_j>0$ for $j\in[\ell]$ so that $\sum_j\tau_j=1$. The
\emph{domain} is the polytope
\begin{equation*}
   D \eqdef \Bigl\{ p\in\R^m\,:\,
    p_i\ge 0\, (i\in[m]), \quad
    p_{T_j} = \tau_j\, (j\in[\ell]) \,\Bigr\}.
\end{equation*}
Thus the domain $D$ describes probability distributions on $[m]$ with
prescribed marginals: the blocks $T_j$ and their probabilities $\tau_j$
are fixed. Let $\mathcal S\subseteq 2^{[m]}$ be the finite family of subsets
that actually occur, and let
\begin{equation*}
  f\eqdef\sum_{S\in\mathcal S}c^f_S\,\eta(p_S), \qquad
  g_j\eqdef\sum_{S\in\mathcal S} c^{g_j}_S\,\eta(p_S)\ \ (j=1,2),
\end{equation*}
with fixed (integer) coefficients $c^{\bullet}_S$. It is assumed that $f$,
$g_1$ and $g_2$ are non-negative on $D$. The optimization problem is
\begin{equation}\label{eq:optprob}
  \mbox{minimize } f(p) \quad\mbox{subject to}\quad
  p\in D, \quad g_1(p)\le x_1, \quad g_2(p)\le x_2.
\end{equation}

In our case the atoms are the values of $(a,b,c,d)$ with $\Prob(a,b)>0$.
For the $n=4$ necklace the blocks $T_j$ correspond to the $\ell=8$ edges of
the $8$-cycle, $\tau_j=1/8$, and if $c$ and $d$ take $k_c$ and $k_d$ values,
then $m=8k_ck_d$. Every entropy is a sum of terms $-\eta(p_S)$, where $S$
runs over the atoms belonging to a fixed value of the marginal in question.
Writing $p_{uv}$, $p_u$, $p_{au}$, $p_{abu}$, etc.\ for the probability that
$(c,d)$, $c$, $(a,c)$, $(a,b,c)$, etc., respectively, takes the indicated
value,
\begin{align*}
  f &= \I(c,d) = \sum_{u,v}\eta(p_{uv})-\sum_u\eta(p_u)-\sum_v\eta(p_v),\\
  g_1 &= \I(a,b\|c) = \sum_{a,b,u}\eta(p_{abu})+\sum_u\eta(p_u)
        -\sum_{a,u}\eta(p_{au})-\sum_{b,u}\eta(p_{bu}),
\end{align*}
$g_2=\I(a,b\|d)$ is analogous, and $x_1=x$, $x_2=y$; all coefficients are
$\pm1$. By (\ref{eq:zdef2}), the infimum of (\ref{eq:optprob}) over all
alphabet sizes is $z(x,y)$ when $x,y>0$, and an upper bound on it
otherwise. We may also assume that both constraints hold
with equality: if, say, $g_1(p)<x$, then mixing $c$ with a new constant
value, the construction behind (\ref{eq:w2-1}), raises $\I(a,b\|c)$ to
exactly $x$ and multiplies $\I(c,d)$ by a factor less than one. The
witnesses reported in Section~\ref{subsec:result} satisfy both constraints
with equality.

\subsection{Why the textbook machinery does not apply verbatim}\label{subsec:why}

Problem (\ref{eq:optprob}) looks innocent: analytic functions, a polytope
and two additional constraints. The difficulties come from the following
sources.

\paragraph{Non-convexity.}

Since $\eta$ is convex, each of $f$, $g_1$ and $g_2$ is a difference of two
convex functions, a so-called DC function \cite{horst-tuy}; neither $f$ nor
the feasible set $\{g_1\le x_1,\,g_2\le x_2\}$ is convex. (Mutual
information is concave in the input distribution and convex in the channel
\cite{yeung-book}; in (\ref{eq:optprob}) both change at the same time.)
Consequently, there are many local minima; the rough surface in Figure
\ref{fig:origW-4} is a symptom of this. Optimality conditions can only be
necessary conditions for local optimality, and no computed point carries a
certificate of global optimality. Each computed value is just an upper bound
on $z(x,y)$, and its quality can only be judged by comparing independent
runs and by checking it against the structural properties in Claim
\ref{claim:w2}.

\paragraph{Unknown alphabets and sparse supports.}

For the tension region, the alphabet size of the auxiliary variable can be
bounded (Claim \ref{claim:tension-1}). No such bound is known for the
Ingleton region, and the numerical evidence suggests that none exists.

A one-sided bound follows from the support lemma \cite{Csiszar.Korner}. Fix
$d$. Then $\I(a,b\|c)$, $\I(a,b\|d)$ and $\I(c,d)=\H(d)-\H(d\|c)$ are
determined by the averages, over the values $\gamma$ of $c$, of the
conditional distribution of $abd$ given $c=\gamma$, of $\I(a,b\|c{=}\gamma)$
and of $\H(d\|c{=}\gamma)$. Hence $c$ can be replaced by a variable with at
most $|A|\,|B|\,|D|+1$ values without changing the triplet, where $A$, $B$,
$D$ are the alphabets of $a$, $b$, $d$; and symmetrically for $d$. These
bounds do not combine into an absolute one, as each depends on the size of
the other alphabet.

Thus
the dimension $m=8k_ck_d$ of the problem is itself unknown. Moreover, for
fixed alphabets the minimizers lie on low-dimensional faces of $D$: in the
final result (Section~\ref{subsec:result}) less than one fifth of the $m$
coordinates are positive. Which coordinates vanish, that is, which face of
$D$ contains the minimizer, is a combinatorial choice among exponentially
many possibilities.

\paragraph{Singularity on the boundary.}

Let $p\in D$ and let $d$ be a direction such that $p+td\in D$ for small
$t>0$; in particular, $d_S\ge0$ whenever $p_S=0$. If $p_S=0$, then
$\eta(p_S+td_S)=d_S\,t\log t+t\,\eta(d_S)$, while for $p_S>0$ the change is
$O(t)$. Therefore
\begin{equation}\label{eq:tlogt}
   f(p+td) = f(p) + \kappa_f(d)\,t\log t + O(t), \qquad
   \kappa_f(d) \eqdef \sum_{S:\,p_S=0} c^f_S\,d_S,
\end{equation}
and similarly for $g_1$ and $g_2$. Consequently, the following problems
arise.
\begin{itemize}
\item
$f$ and $g_j$ are differentiable only in the relative interior of the face
of $D$ containing $p$; at the boundary of this face the one-sided
directional derivatives are infinite unless $\kappa(d)=0$. In particular,
$f$ is not locally Lipschitz there (the modulus of continuity of $\eta$ at
$0$ is $t\log(1/t)$), so Clarke's generalized gradient \cite{clarke} is not
available. The limiting subdifferential of variational analysis
\cite{rock-wets,mordukhovich} is defined, but it may be empty or contain
only horizon (singular) subgradients, in which case it yields no usable
optimality condition.

\item
The constraint qualifications (linear independence, Mangasarian--Fromovitz,
Slater) on which the Karush--Kuhn--Tucker (KKT) conditions rest are
formulated for continuously differentiable data
\cite{bertsekas-nlp,nocedal-wright,rockafellar}; here $g_1$ and $g_2$ are
singular on exactly the same faces as $f$.

\item
Numerically, the gradients blow up as coordinates approach zero, so gradient
and projected gradient methods become badly conditioned exactly near the
minimizers, and derivative-based stopping rules are unreliable. Moreover, a
method that only sees the face it is on can never revive a coordinate that
has become zero.
\end{itemize}
The singularity also has a useful side: the sign of $\kappa$ decides whether
a vanishing coordinate should be switched on. Let $L=f+\lambda_1g_1+
\lambda_2g_2$ be the Lagrangian at a KKT point of the face containing $p$.
Since $t\log t<0$ for small $t>0$, a direction $d$ with $\kappa_L(d)>0$ is a
descent direction of infinite slope, and when $\kappa_L(d)=0$ the sign of
the finite $O(t)$ term in (\ref{eq:tlogt}) is decisive. The natural replacement
for the sign conditions of the KKT theorem for the zero coordinates is
therefore $\kappa_L(d)\le 0$ for all admissible $d$, with a non-negative
first-order term whenever $\kappa_L(d)=0$.

The same mechanism gives a heuristic explanation of the slopes of order
$\log(1/x)$ along the axes. Starting from a witness with $\I(a,b\|c)=0$, a
direction $d$ with $\kappa_{g_1}(d)=0$ and $\kappa_f(d)>0$ increases
$\I(a,b\|c)$ by $O(t)$, while $\I(c,d)$ decreases by a multiple of
$t\log(1/t)$. Thus $z(0,y)-z(x,y)$ is of order $x\log(1/x)$, and the partial
derivative in $x$ is of order $\log x$. We could not make this argument
rigorous.

\paragraph{Degeneracy.}

Minimizers are never isolated. Relabeling the values of $c$ or $d$, and the
symmetries of the $(a,b)$ distribution, map minimizers to minimizers. More
importantly, if a value of $c$ is unused, then splitting another value of
$c$ into two values with proportional conditional distributions changes none
of $f$, $g_1$ and $g_2$, so $f$ is constant along a whole segment through
the minimizer. Hence the Hessian of the Lagrangian is singular on the
critical cone; the classical second-order sufficient conditions, which would
imply that the minimizer is strict, never hold; and Newton-type methods
need regularization. Along the diagonal $x=y$ the gradients of $g_1$ and
$g_2$, restricted to the face, are nearly parallel at the computed
minimizers, so even the linear independence constraint qualification fails
there, and the Lagrange multipliers are not determined.

\paragraph{Scale and accuracy.}

Finally, a practical issue: the surface is computed on a grid of
$401\times401$ points, that is, for $160\,801$ separate problems, each with
up to a few thousand variables. The values are needed with high accuracy
(about $10^{-9}$), since the finer structure of the surface becomes visible
only in the differences of nearby values (see Section~\ref{sec:visual}).

\subsection{How the difficulties were handled}\label{subsec:tricks}

The optimization software combines a few standard ideas, adapted to the
structure of (\ref{eq:optprob}). We only sketch them here.

\paragraph{Parametrization and multiplicative updates.}

Writing $\Prob(a,b,c,d)=\Prob(a,b)\,q(c,d\|a,b)$, the domain $D$ becomes the
product of $\ell=8$ simplices, one for each block $T_j$, and the linear
constraints disappear. On this product the basic step is the multiplicative
(exponentiated gradient, or entropic mirror descent) update
\cite{nemirovski-yudin,beck-teboulle}
\begin{equation*}
   p_i \leftarrow p_i\,e^{-\beta\,\partial_i L(p)},
\end{equation*}
followed by normalization within the block of $i$, where $L$ is an
(augmented) Lagrangian and the step size $\beta>0$ is found by a line
search. Since $\partial_iL$ is a combination of the terms $\log p_S$, the
factor $e^{-\beta\partial_iL}$ is a product of powers of marginal
probabilities: the logarithmic singularity of the gradient is absorbed by
the multiplicative form, positivity is preserved, and no projection is
needed. The same mechanism makes the Blahut--Arimoto algorithm work for
channel capacity and rate-distortion problems \cite{blahut,arimoto}. The two
entropic constraints are handled by the augmented Lagrangian method (method
of multipliers) \cite{hestenes,powell,rock73,lagrmult}; unlike a plain
penalty method or a method which keeps every iterate feasible, it neither drifts
away from the starting basin nor crawls along the curved constraint
surfaces.

\paragraph{Managing the support.}

A multiplicative step cannot revive a zero coordinate, and a descent method
does not leave the face it lives on. Therefore the continuous steps are
interleaved with discrete ones. Two values of $c$ (or of $d$) are merged
when this decreases $\I(c,d)$ while keeping the constraints; values carrying
negligible probability are removed; random perturbations with a small
uniform admixture reopen empty coordinates; and zero coordinates, as well as
new values of $c$ or $d$, are switched on with masses ranging from $10^{-6}$
down to $10^{-12}$ where the $\kappa$-test above indicates an infinitely
steep descent. The alphabets are thus grown and shrunk adaptively.

\paragraph{Continuation over the grid.}

Problems at neighboring grid points have nearby solutions. The surface
was first computed on a coarse grid with step $0.01$, then refined to step
$0.005$, and finally to $0.0025$. At each refinement, and in repeated sweeps
afterward, solutions were propagated, in both directions, along rows, columns
and diagonals, and also along the ``knight move'' directions $(2,1)$ and
$(1,2)$, which are close to the directions of the creases of the surface.
Exact symmetries and inequalities were used to transfer solutions as well:
swapping $c$ and $d$ gives $z(x,y)=z(y,x)$, and mixing $c$ with a new
constant value, the construction behind (\ref{eq:w2-1}), turns a witness at
$(x,y)$ into a witness at every $(x',y)$ with $x\le x'\le r$, with $\I(c,d)$
multiplied by $(r-x')/(r-x)$. In this way the computed surface satisfies
symmetry, monotonicity and (\ref{eq:w2-1}) exactly. The computational effort
was concentrated where it was needed: points where the surface is well
approximated by a quadratic fitted to the neighboring values received
only a cheap polish, while the creases and the steep band along the axes
received the full treatment.

\paragraph{Final polishing.}

Each witness was then brought to a KKT point of its face by a sequential
quadratic programming (Newton-type) iteration using exact second derivatives
\cite{nocedal-wright}, and was adjusted so that both constraints hold with
equality up to $10^{-9}$.

\subsection{The result}\label{subsec:result}

For the $n=4$ necklace distribution, the result is a list of $160\,801$
distributions, one for each point $(x,y)$ of the $401\times401$ grid with
step $0.0025$ on $[0,1]^2$. In accordance with the data files, entropies in
this subsection are measured in bits, so that $r=\I(a,b)=1$. Each entry
records the alphabet sizes of $c$ and $d$, and the conditional distributions
$q(c,d\|a,b)$ for the eight possible $(a,b)$ pairs. Every entry satisfies
$\I(a,b\|c)=x$ and $\I(a,b\|d)=y$ with an error of at most $10^{-9}$, and
the recorded value agrees, up to $10^{-9}$, with $\I(c,d)$ recomputed from
the distribution. Consequently, each recorded value is, up to rounding, an
upper bound on $z(x,y)$ witnessed by an explicit distribution. The complete
list is available from Zenodo \cite{w401K-data}.

The recorded $z(x,y)$ value is positive at about $46.26\%$ of the grid points; at the
remaining points it is zero. At the origin it is $1=r$, in accordance with
Claim~\ref{claim:n-l-h}. Along the diagonal, for $0<x=y\le 0.45$ the
recorded values coincide with $1-h(x)$ (in bits).
All of these diagonal distributions are from the one-parameter family
(\ref{eq:distro}) where only non-zero probabilities are shown. All four variables
take values $0,\dots,3$; addition and subtraction are modulo $4$. For fixed
$a,b$ the auxiliary variables $c,d$ are Bernoulli with parameter $x$.
\begin{equation}\label{eq:distro}
  \begin{array}{l|cc}
  a=b   & c=b & c=b\m-1 \\ \hline
  d=a   & 1-x & 0 \\
  d=a\m+1 & 0   & x
  \end{array}
  \qquad \quad
  \begin{array}{l|cc}
  a+1=b & c=b & c=b\m-1 \\ \hline
  d=a   & x & 0 \\
  d=a\m+1   & 0 & 1-x
  \end{array}
\end{equation}

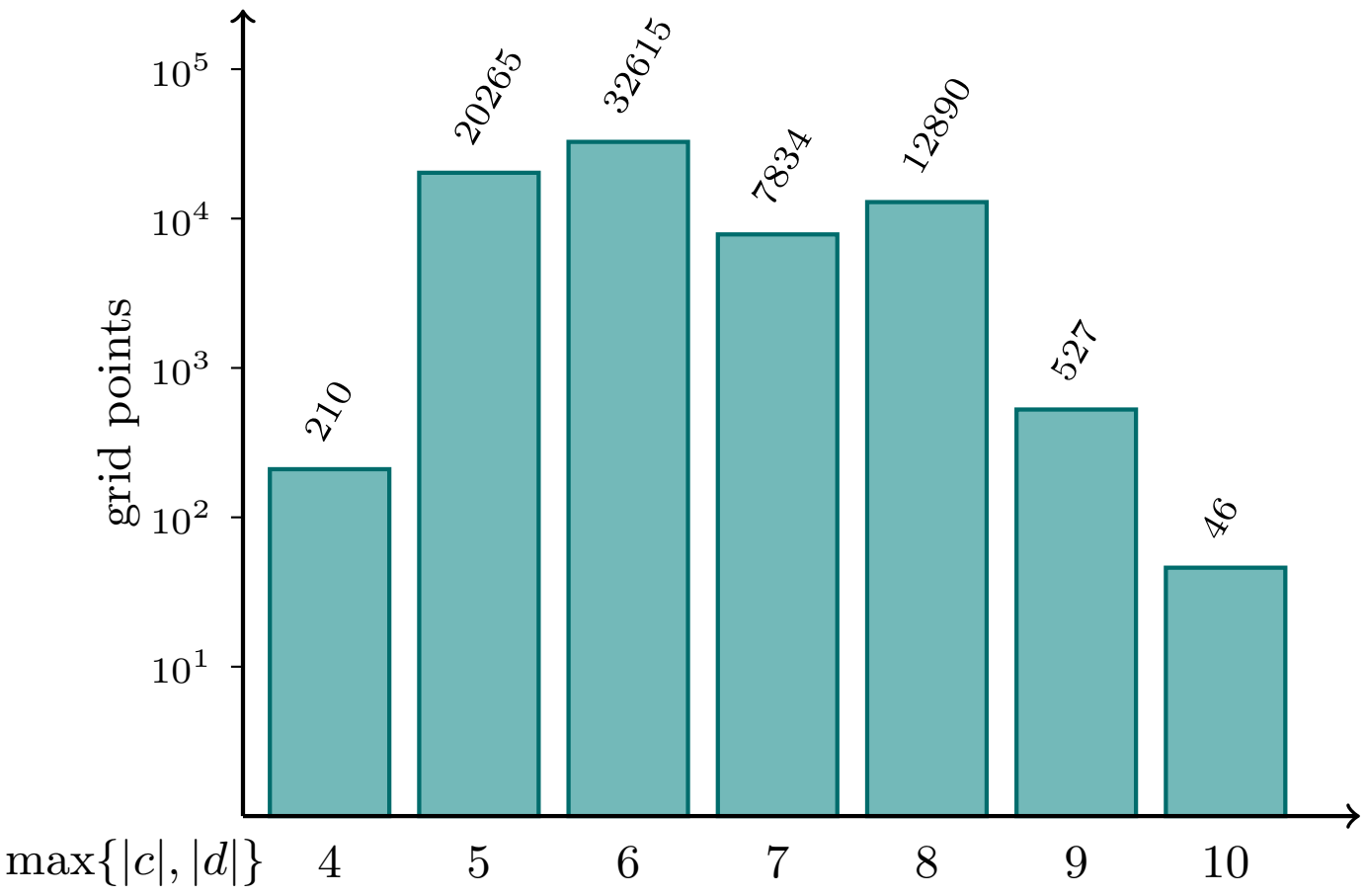
\begin{figure}[htb]
\centering
\begin{tikzpicture}
  \foreach \x/\val/\barheight [count=\i] in {
    4/210/2.3222,
    5/20265/4.3067,
    6/32615/4.5134,
    7/7834/3.8940,
    8/12890/4.1103,
    9/527/2.72182,
    10/46/1.6628
  } {
    \filldraw[fill=teal!55, draw=teal!85!black, thick]
      (\i-0.9, 0) rectangle (\i-0.1, \barheight);
    \node[above, font=\scriptsize, rotate=60, anchor=south west]
      at (\i-0.5, \barheight) {\val};
    \draw (\i-0.5, -0.08) node[below, font=\small] {\x};
  }
  \draw[->, thick] (-0.08, 0) -- (7.4, 0);
  \draw (-0.8,-0.03)  node[below, font=\small] {$\max\{|c|,|d|\}$};
  \draw[->, thick] (-0.08, 0) -- (-0.08, 5.4)
    node[left=1.6em, midway, rotate=90, anchor=south, font=\small] {grid points};
  \foreach \expval in {1, 2, 3, 4, 5} {
    \draw (-0.08, \expval) -- (-0.16, \expval)
      node[left, font=\scriptsize] {$10^{\expval}$};
  }
\end{tikzpicture}%
\caption{Distribution of the maximum alphabet size for $z>0$.}\label{fig:alphabet-size}
\end{figure}

\begin{Conjecture}\label{conj:diag}
For the $n=4$ necklace distribution, measuring entropies in bits,
$z(x,x)=1-h(x)$ for $0\le x\le 0.45$.
\end{Conjecture}
The number of distributions grouped by the larger of the two auxiliary alphabet
sizes is shown in Figure \ref{fig:alphabet-size}.
We took special care to reduce the alphabet sizes as much as possible; the
reported distributions have the smallest alphabet size we could find for
the corresponding $\<x,y,z\>$ point within a tolerance of $10^{-6}$;
there is no guarantee, however, that these sizes are minimal.
These witness distributions
are sparse: they have between $8$ and $74$ positive atoms with a median of $30$; the
density is between $6\%$ and $19\%$ of the $8\,|c|\,|d|$ possibilities.

\begin{figure}[ht]
\centering
\includegraphics[width=0.95\textwidth]{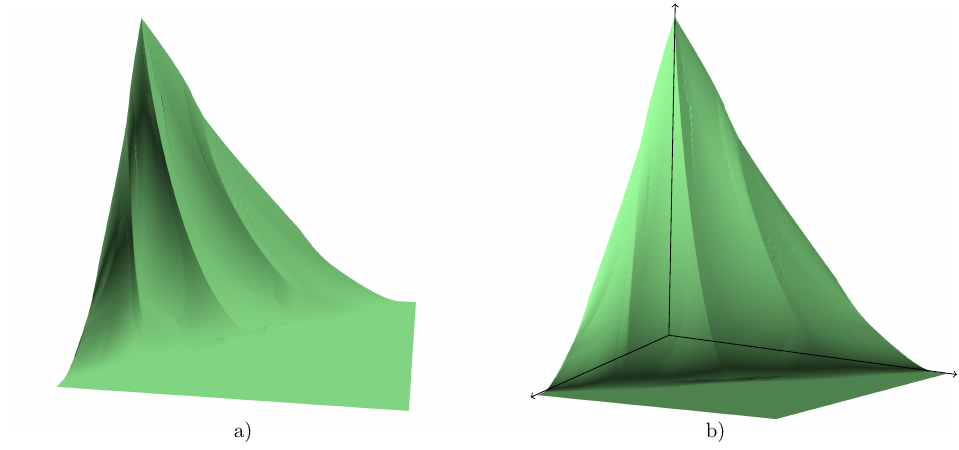}
\caption{The lower envelope of the Ingleton region of the $n=4$
necklace distribution, computed on the $401\times401$ grid, seen from two
viewpoints: a) top view;  b) view from the origin.}\label{fig:w401K}
\end{figure}

The computed surface is shown in Figure \ref{fig:w401K} from two different
viewpoints. The roughness has almost disappeared, and several new
features have emerged. The most prominent ones are the additional creases next
to the diagonal crease, which was already visible in Figure
\ref{fig:origW-4}. Another interesting and unexpected feature is that the
flat base not only covers the triangle with corners $(0,r)$, $(r,r)$ and
$(r,0)$, but also extends over the diagonal like a wave.
We conjecture that this surface is within a
fraction of $10^{-3}$ of the true lower envelope.

We summarize what these computations guarantee and what they do not. Each
recorded value is an upper bound on $z(x,y)$, certified by an explicit
witness distribution up to the stated $10^{-9}$ rounding; it can be checked
independently from the data \cite{w401K-data}. No lower bound is certified:
because of the non-convexity discussed in Section~\ref{subsec:why}, a
computed value may exceed the true minimum. The evidence that the gap is
small is indirect. Every grid point was re-optimized several times in the
continuation sweeps, starting from the solutions at its neighbors; the
computed surface satisfies symmetry, monotonicity and (\ref{eq:w2-1})
exactly; at the origin it attains the proven value $z(0,0)=r$ of
Claim~\ref{claim:n-l-h}; and its lowest point in the $\<1,1,1\>$ direction
agrees with the Ingleton value of the explicit family of
Section~\ref{sec:ing-necklace}.

\section{Structure of extremal distributions}\label{sec:visual}

At each grid point $(x,y)$ the optimizer described in Section
\ref{sec:optim} returns a joint distribution
$P(s,\gamma,\delta)$, where the source point $s$ is uniform on the eight vertices
of the $8$-cycle (so $s$ determines the values of $a$ and $b$;
$\H(s)=\log_2 8=3$ bits) and $\gamma,\delta$ are the letters
of the auxiliary variables $(c,d)$. The distribution $P$ is determined only
up to a permutation of the letters of $c$ and of $d$, and up to the
dihedral group of order~$16$ acting on the $8$-cycle. Choosing a
canonical representative is a discontinuous operation, since at a
near-tie an arbitrarily small change flips the chosen symmetry element.
We therefore attach to each distribution numbers that are invariant
under all of these symmetries and continuous in $P$.

\subsection{The feature vector}

These numbers, all between $0$ and $1$, form the ``feature
vector'' of $P$. Draw a letter
$\gamma$ according to $P(c)$, then draw two source points from the $8$-cycle
independently according to the conditional distribution $P(\cdot\|\gamma)$,
and record their cyclic distance
$\mu\in\{0,1,2,3,4\}$. (Distances $\mu$ and $-\mu$ are identified since a
reflection of the cycle exchanges them.) The probability of distance $\mu$
is
\begin{equation*}
  S_c(\mu)\eqdef\sum_\gamma P(\gamma)\sum_{s} P(s\|\gamma)\,
     \bigl[P(s\m+\mu\| \gamma)+P(s\m-\mu\|\gamma)\bigr],\qquad \mu=1,2,3,
\end{equation*}
with a single term $P(s\|\gamma)P(s+\mu\|\gamma)$ in place of the bracket
for $\mu=0$ and $\mu=4$; vertex indices are taken modulo $8$. $S_d(\mu)$
is defined in the same way with $d$ in place of $c$. The numbers $S_c(\mu)$
measure how coarse the partition of the cycle induced by $c$ is, and how the
source points sharing a letter are placed relative to each other. Thus $S_c(0)$
is large when $c$ nearly determines $s$, $S_c(1)$ is large when the letters
cover adjacent pairs, and $S_c(2)$ and $S_c(4)$ capture the ``every second point''
families. The vector $\<S_c(\mu), S_d(\mu): \mu=0,\dots,4\>$ is completed by the normalized
residual entropy
\begin{equation*}
  S\eqdef\frac{\H(a,b\|c,d)}{\H(a,b)}=\frac{\H(a,b\|c,d)}{3}\in[0,1],
\end{equation*}
which vanishes exactly when $s=(a,b)$ is a function of $(c,d)$. The feature
vector of the distribution is
\begin{equation*}
  \mathbf{S}\eqdef \< S_c(\mu), S_d(\mu),S : \mu=0,\dots,4\>\in [0,1]^{11}.
\end{equation*}
Since $\sum_{\mu=0}^{4}S_c(\mu)=\sum_{\mu=0}^{4}S_d(\mu)=1$, this vector
has nine independent coordinates. All eleven coordinates are
kept, so the feature vector $\mathbf S\in\R^{11}$ lies in a $9$-dimensional
affine subspace, and its covariance matrix has rank $9$.

\subsection{Principal components}

Only grid points with $z(x,y)>10^{-9}$ are used; the region where the
minimum is close  to zero is left blank. For each remaining grid point $t$
the feature vector $\mathbf{S}_t$ of the minimizer distribution is computed.
These vectors are centered: $\tilde{\mathbf S}_t = \mathbf{S}_t -
\bar{\mathbf S}$, and then the covariance matrix
\begin{equation*}
  C \eqdef \frac1N\sum_{t=1}^{N}\tilde{\mathbf S}_t\,\tilde{\mathbf
S}_t^{\,\top}
\end{equation*}
is diagonalized and the eigenvectors and eigenvalues are extracted:
$C\mathbf e_k=\lambda_k\mathbf e_k$ with $\lambda_1\ge\lambda_2\ge\dots$.
The feature vectors are \emph{not} standardized: all of them are probabilities or
normalized entropies on the same $[0,1]$ scale, and using the covariance
rather than the correlation matrix keeps distances proportional to distances
between descriptors. The $k$-th feature score of the grid point $t$, denoted
by $f_{k,t}$, is the length of the projection of the centered feature vector
$\tilde{\mathbf S}_t$ onto the $k$-th eigenvector, that is,
\begin{equation*}
  f_{k,t}\eqdef \tilde{\mathbf S}_t\cdot\mathbf e_k .
\end{equation*}
For the Zenodo dataset \cite{w401K-data} the total variance is $\operatorname{tr}C\approx 0.04306$,
and the leading eigenvalues are
\begin{center}
\begin{tabular}{|crrr|}
\hline
$k$ & $\lambda_k$ & share & cumulative\\
\hline
1 & $0.02765$ & $64.2\%$ & $64.2\%$\\
2 & $0.01134$ & $26.3\%$ & $90.6\%$\\
3 & $0.00206$ & $4.8\%$  & $95.4\%$\\
4 & $0.00146$ & $3.4\%$  & $98.7\%$\\
\hline
\end{tabular}
\end{center}
with the remaining five non-zero eigenvalues below $0.5\%$ each. The
loadings (components of $\mathbf e_k$) are listed in Table
\ref{table:loading}.
\begin{table}[htp]
\centering
\begin{tabular}{|crrr|}
\hline
feature & $\mathbf e_1$ & $\mathbf e_2$ & $\mathbf e_3$\\
\hline
$S_c(0)$ & $ 0.474$ & $ 0.486$ & $-0.158$\\
$S_c(1)$ & $ 0.259$ & $ 0.210$ & $ 0.451$\\
$S_c(2)$ & $-0.334$ & $-0.400$ & $ 0.292$\\
$S_c(3)$ & $-0.291$ & $-0.224$ & $-0.317$\\
$S_c(4)$ & $-0.108$ & $-0.072$ & $-0.268$\\
$S_d(0)$ & $-0.474$ & $ 0.486$ & $-0.158$\\
$S_d(1)$ & $-0.259$ & $ 0.210$ & $ 0.451$\\
$S_d(2)$ & $ 0.334$ & $-0.400$ & $ 0.292$\\
$S_d(3)$ & $ 0.291$ & $-0.224$ & $-0.317$\\
$S_d(4)$ & $ 0.108$ & $-0.072$ & $-0.268$\\
$S$      & $ 0.000$ & $-0.093$ & $-0.172$\\
\hline
\end{tabular}
\caption{Components of the first three eigenvectors of the Zenodo dataset.}\label{table:loading}
\end{table}
The first component is antisymmetric in $c$ and $d$: it measures how
much sharper the partition induced by $c$ is than the one induced by
$d$, and changes sign under the reflection $(x,y)\mapsto(y,x)$.  The
second is symmetric in $c$ and $d$ and measures the overall sharpness
of the two partitions. Together, these two account for about $90.6\%$ of the
variance and vary relatively smoothly across the domain. The third component
(also symmetric in $c$ and $d$, with a $4.8\%$ share) shows the internal
structure of the surface more prominently.

\begin{figure}[ht]
\centering\footnotesize
\begin{minipage}{0.32\textwidth}\centering
  \includegraphics[width=\textwidth]{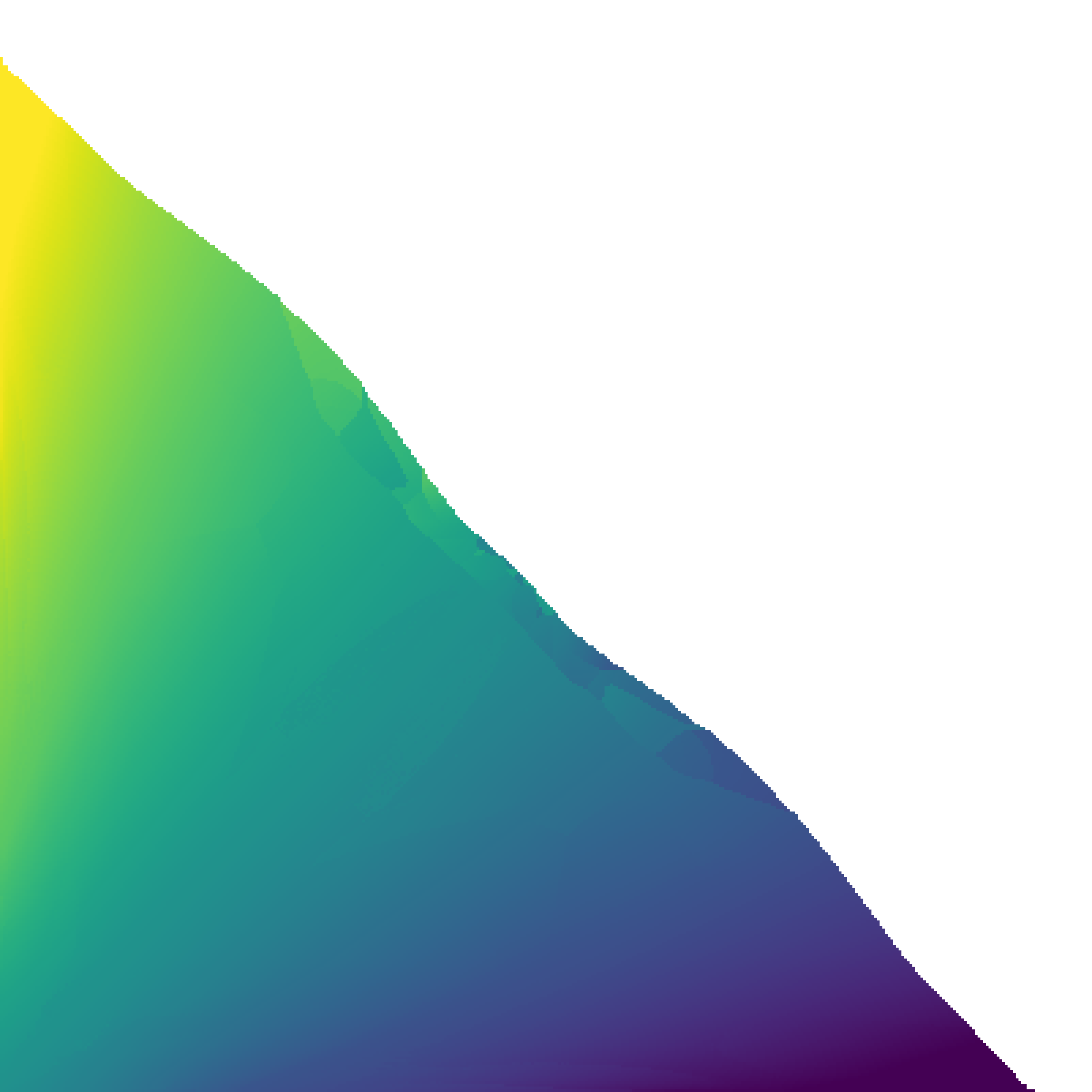}\\ $f_1$ score
\end{minipage}\hfill
\begin{minipage}{0.32\textwidth}\centering
  \includegraphics[width=\textwidth]{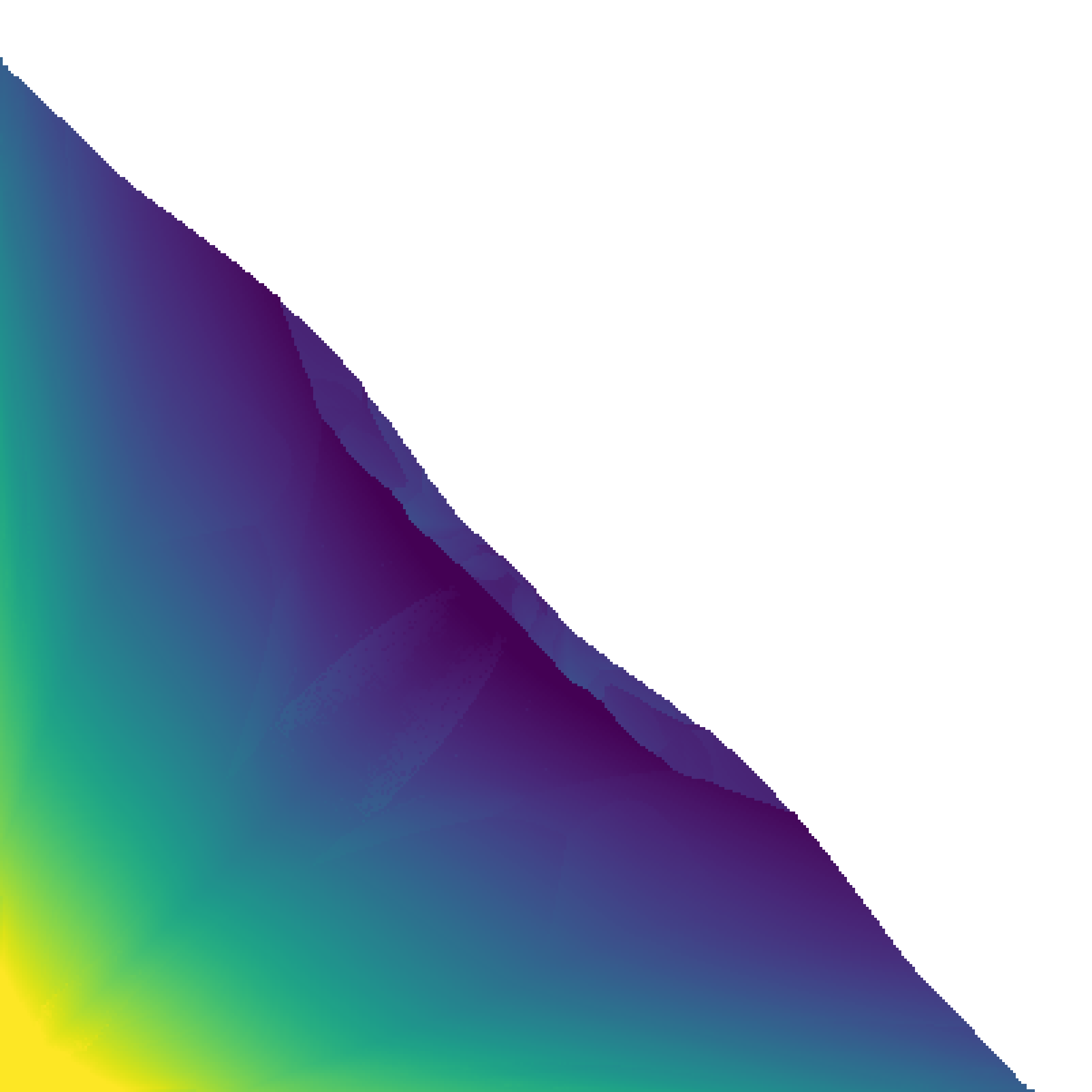}\\ $f_2$ score
\end{minipage}\hfill
\begin{minipage}{0.32\textwidth}\centering
  \includegraphics[width=\textwidth]{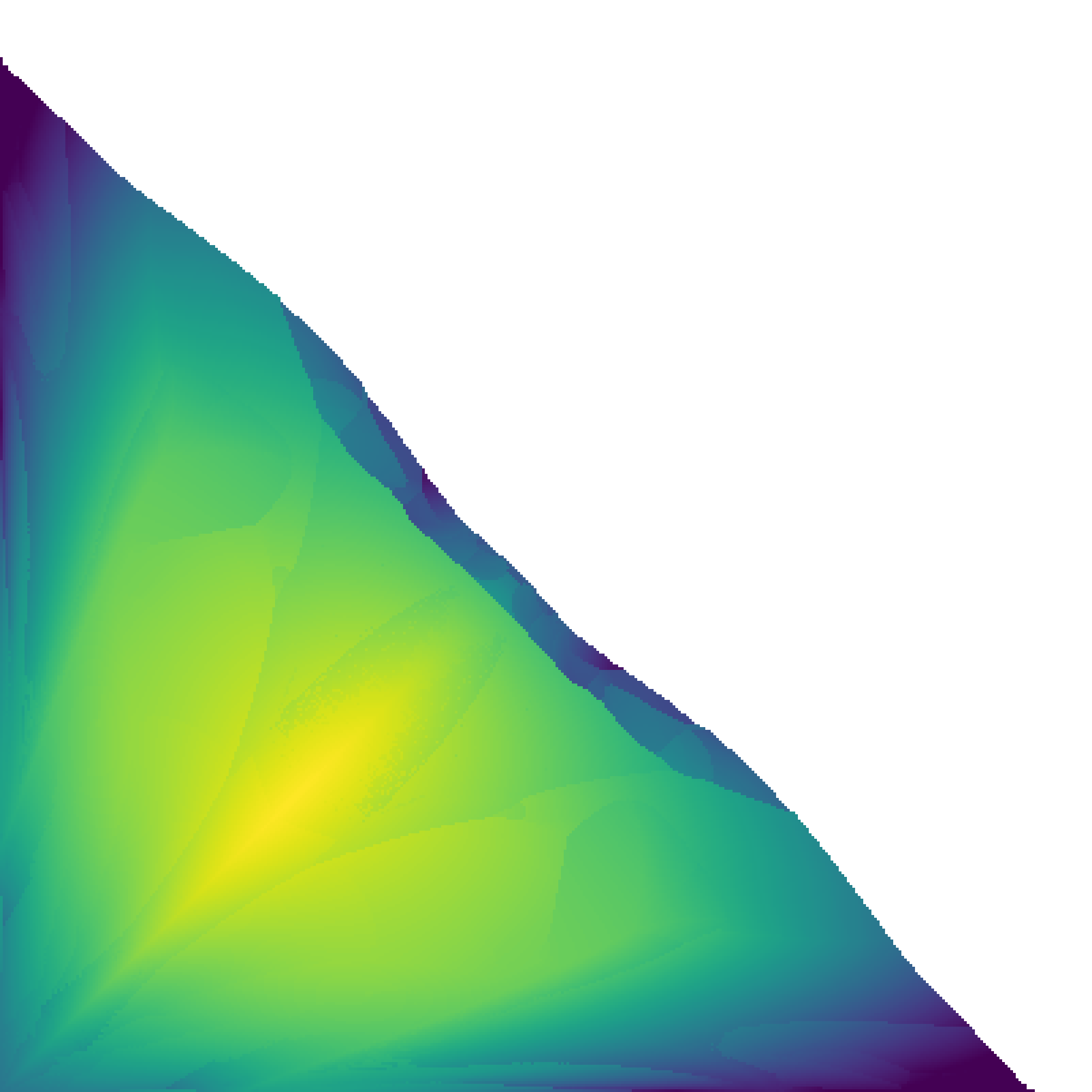}\\ $f_3$ score
\end{minipage}
\caption{Scores of the optimal distributions on the first three
principal components of the feature vector
($64.2\%$, $26.3\%$ and $4.8\%$ of the variance). The region where
the minimum is zero is left blank.}
\label{fig:structure-images}
\end{figure}

The first three feature scores $f_1$, $f_2$ and $f_3$, are visualized on Figure
\ref{fig:structure-images}. Scores are centered and scaled by the $99$th
percentile so that approximately $1\%$ of the points saturate. Colors
have been adjusted so that equal differences in the score appear as equal
differences in the brightness. Each grid point is drawn as a square cell
with $x$ running to the right, and $y$ upward.

\subsection{A local quadratic approximation}

\begin{figure}[htb]
\centering\footnotesize
\includegraphics[width=0.95\textwidth]{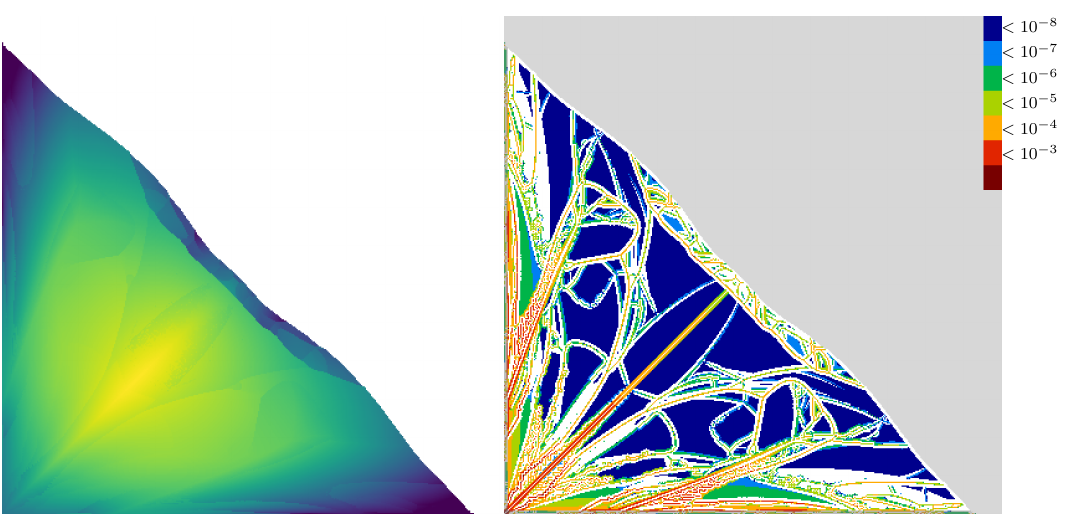} \\
\hfill $f_3$ score \quad  \hfill \quad Quadratic discrepancy \hfill\rule{0pt}{0pt}
\caption{Structural features of the Ingleton region: the $f_3$ score and the
quadratic discrepancy. The light gray area is the $z=0$ region; the heat map
is logarithmic.}\label{fig:struct2}
\end{figure}

The lower envelope $z(x,y)$ of the Ingleton region is locally Lipschitz by
Claim~\ref{claim:w2}, and thus continuous, but it is not necessarily
smooth: the surface might contain creases. Using only geometric properties
of the surface, one can locate creases by finding those grid points $p$
where the value differs significantly from the local quadratic
approximation fitted to the grid points in the punctured neighborhood
\begin{equation*}
    \{p'\neq p :\; \norm p'-p\norm_2 <\eps \}.
\end{equation*}
The right image in Figure \ref{fig:struct2} is the
heat map of this difference on a logarithmic scale. The orange and deep
red colors clearly show the three main creases: one along the diagonal, one
in the lower part and one in the upper part. Near the $x=0$ and $y=0$ edges
the surface drops proportionally to $x\log(1/x)$; here quadratic
approximation gives poor results. The light gray area is the $z=0$ region;
its wave-like boundary is easy to see. For comparison, the $f_3$ score is
shown on the left-hand side; structures revealed by the two images are
strikingly similar.
Along the diagonal crease the optimal distributions belong to the explicit
one-parameter family (\ref{eq:distro}). For the two symmetric side creases
we found a two-parameter family of candidate distributions, but we could
not single out a one-parameter subfamily that follows the crease, and the
optimal distributions on the two sides of these creases are quite
different. Explaining these creases remains open.

\section{The case of symmetric erasure distributions}\label{sec:examples}

The optimization program discussed in Section \ref{sec:optim} was also applied
to other, simpler distributions, namely those of symmetric, binary erasure
channels. These distributions have the probability table
\begin{equation*}\begin{array}{r|cc}
     & a{=}0  &  a{=}1 \\
     \hline
b{=}0  & 0    &   p  \\
b{=}1  & p    &  1-2p
\end{array}\end{equation*}
for some positive $p\le 1/2$. Let us start with two observations about their
Ingleton region $\mathcal W_p$ and its lower envelope $z_p(x,y)$.

\begin{Claim}\label{claim:smallp}
For $p\le 1/4$ the lower envelope $z_p(x,y)$ collapses to zero.
\end{Claim}
\begin{proof}
By Claim~\ref{claim:w2}, $z$ is non-increasing in both the $x$ and $y$
directions; thus it suffices to show that $z(0,0)=0$.
Define the binary random variables $c$ and $d$, jointly distributed with $(a,b)$,
by the table
\begin{equation*}\begin{array}{ccccc}
  a & b & c & d & \mbox{prob} \\[2pt]\hline
  \rule{0pt}{10pt}1 & 0 & 0 & 0 & p \\
  0 & 1 & 1 & 1 & p \\
  1 & 1 & 0 & 0 & 1/4-p \\
  1 & 1 & 1 & 1 & 1/4-p \\
  1 & 1 & 0 & 1 & 1/4 \\
  1 & 1 & 1 & 0 & 1/4
\end{array}.\end{equation*}
Then $c$ and $d$ are independent, while $\I(a,b\|c)=\I(a,b\|d)=0$,
giving $z(0,0)=0$.
\end{proof}

Recall that $h(p)=-p\log p - (1-p)\log(1-p)$ is the binary entropy function.

\begin{Claim}
For $1/4\le p\le 1/2$, $r=\I(a,b)=2h(p)-h(2p)-2p\log 2$, and
$z_p(0,0)=(\log 2)-h(2p)$. The
latter value is provided by the distribution
\begin{equation*}\begin{array}{ccccc}
  a & b & c & d & \text{\upshape prob} \\[2pt]\hline
  \rule{0pt}{10pt}1 & 0 & 0 & 0 & p \\
  0 & 1 & 1 & 1 & p \\
  1 & 1 & 0 & 1 & 1/2-p \\
  1 & 1 & 1 & 0 & 1/2-p
\end{array}\end{equation*}
\end{Claim}
\begin{proof}
The values of $\I(a,b)$ and $\I(c,d)$ for the specified distribution are clearly
the given ones, so it suffices to show that this distribution minimizes
$\I(c,d)$ subject to the conditions $\I(a,b\|c)=\I(a,b\|d)=0$.
By the data processing inequality, merging two values of $c$ (or two
values of $d$) does not increase the mutual information $\I(c,d)$.
Now, $\I(a,b\|c)=0$ if and only if for every value $\gamma$ of $c$,
the conditional distribution $\Prob(a,b\|c{=}\gamma)$ has either 
$\Prob(a{=}0\|c{=}\gamma)=0$
or $\Prob(b{=}0\|c{=}\gamma)=0$. Values $\gamma_1$ and $\gamma_2\in c$
of the same type
can be merged without affecting the condition $\I(a,b\|c)=0$. This means
that the infimum $z(0,0)$ is also attained by some binary $c$ and $d$ with
the following four marginal distributions for $(a,b)$:
\begin{equation*}\begin{array}{cc}
   & c \\[3pt]
d  & \begin{array}{|c|c|}\hline
\begin{matrix} \rule{0pt}{10pt}0 & 0 \\ p & q_1 \end{matrix} &
\begin{matrix} \rule{0pt}{10pt}0 & 0 \\ 0 & q_2  \end{matrix} \\\hline
\begin{matrix} \rule{0pt}{10pt}0 & 0 \\ 0 & q_3 \end{matrix} &
\begin{matrix} \rule{0pt}{10pt}0 & p \\ 0 & q_4 \end{matrix} \\\hline
     \end{array}
\end{array}\end{equation*}
For a $2\times2$ probability table, $P_{ij}-P_{i\cdot\,}P_{\cdot j}=\pm(P_{00}P_{11}-
P_{01}P_{10})$, with $+$ on the diagonal. Here $P_{00}P_{11}-P_{01}P_{10}
=(p+q_1)(p+q_4)-q_2q_3\ge p^2-\big(\frac{q_2+q_3}{2}\big)^2\ge0$, as
$q_2+q_3\le 1-2p\le 2p$; equality holds only if $q_1=q_4=0$, $q_2=q_3$,
which settles $p=1/4$. For $p>1/4$, $\partial\I/\partial P_{ij}=
\log\frac{P_{ij}}{P_{i\cdot}P_{\cdot j}}-1$ is thus larger on the diagonal
than off it, so moving mass from a diagonal cell with $q_1>0$ or $q_4>0$ to
an off-diagonal cell strictly decreases $\I$. If $q_1=q_4=0$, moving mass
from $q_2$ to $q_3$ changes $\I$ at rate
$\log\frac{q_3(p+q_2)^2}{q_2(p+q_3)^2}$, negative for $q_2>q_3$ since
$q_2(p+q_3)^2-q_3(p+q_2)^2=(q_2-q_3)(p^2-q_2q_3)>0$. Hence every minimizer
has $q_1=q_4=0$, $q_2=q_3$,
\end{proof}

\begin{figure}
\centering\footnotesize
\begin{minipage}{0.33\linewidth}\centering
  \includegraphics[width=\textwidth]{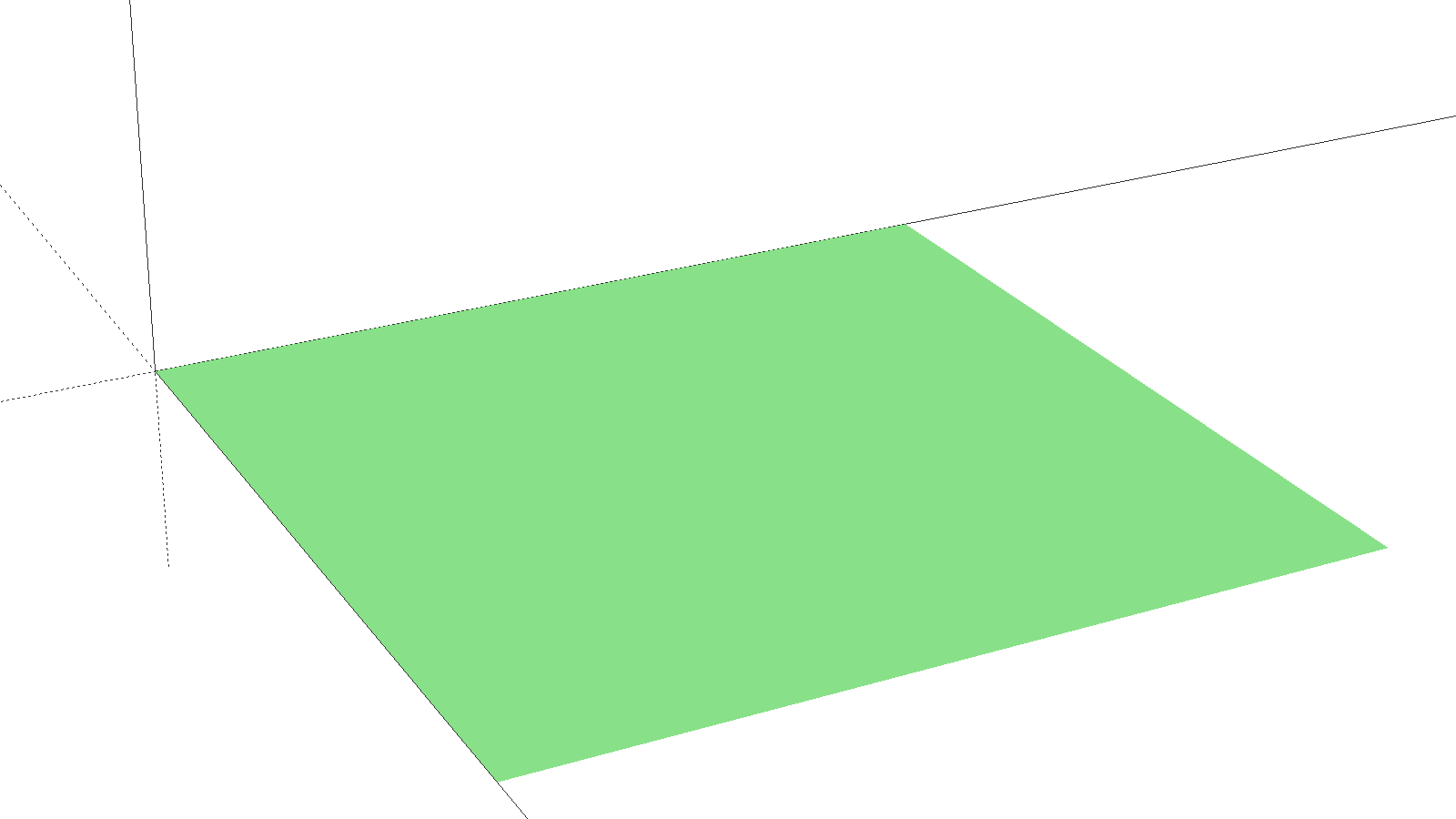}\\ $p\le0.25$
\end{minipage}\kern -10pt
\begin{minipage}{0.33\linewidth}\centering
  \includegraphics[width=\textwidth]{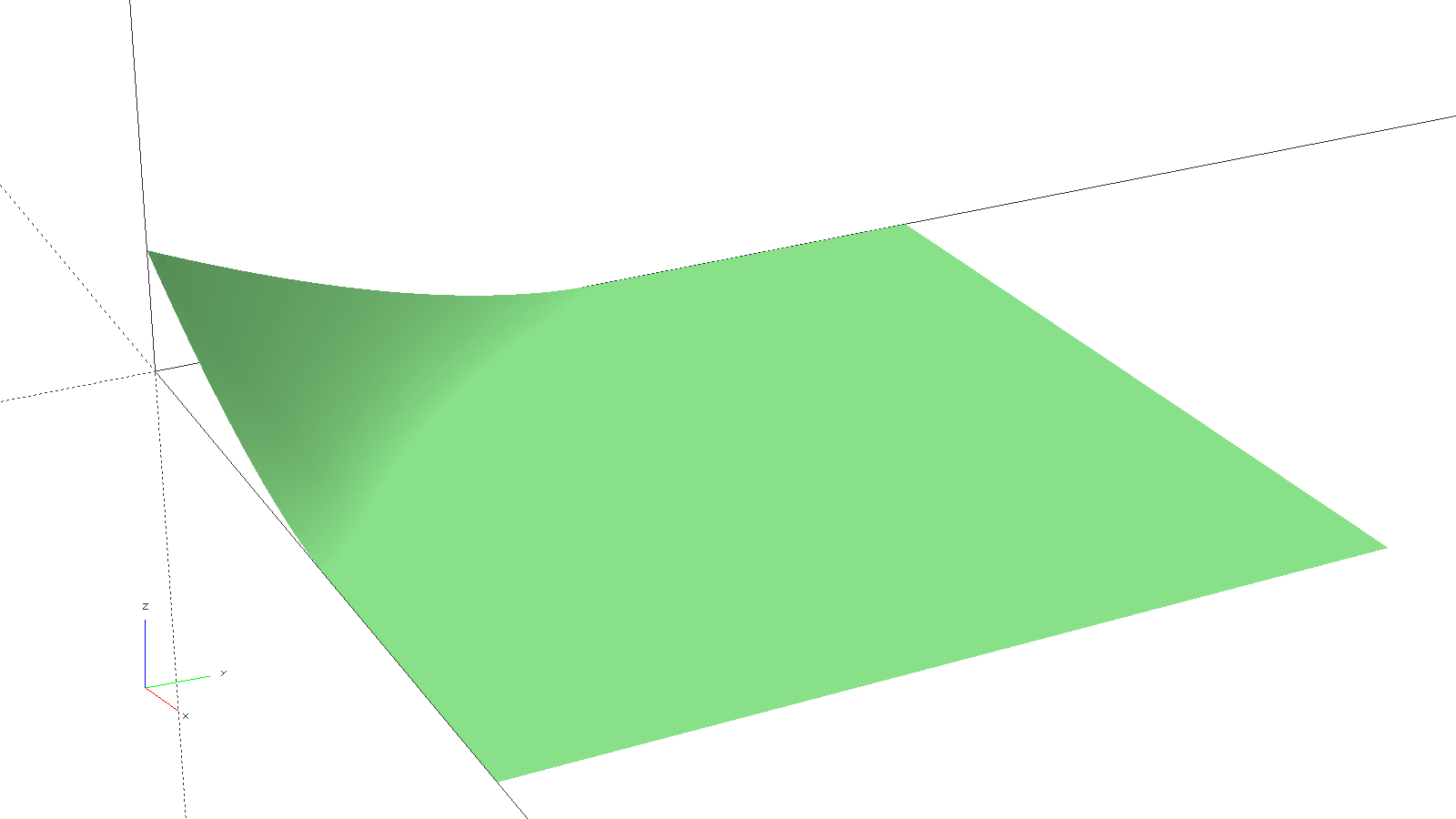}\\ $p=0.3$
\end{minipage}\kern -10pt
\begin{minipage}{0.33\linewidth}\centering
  \includegraphics[width=\textwidth]{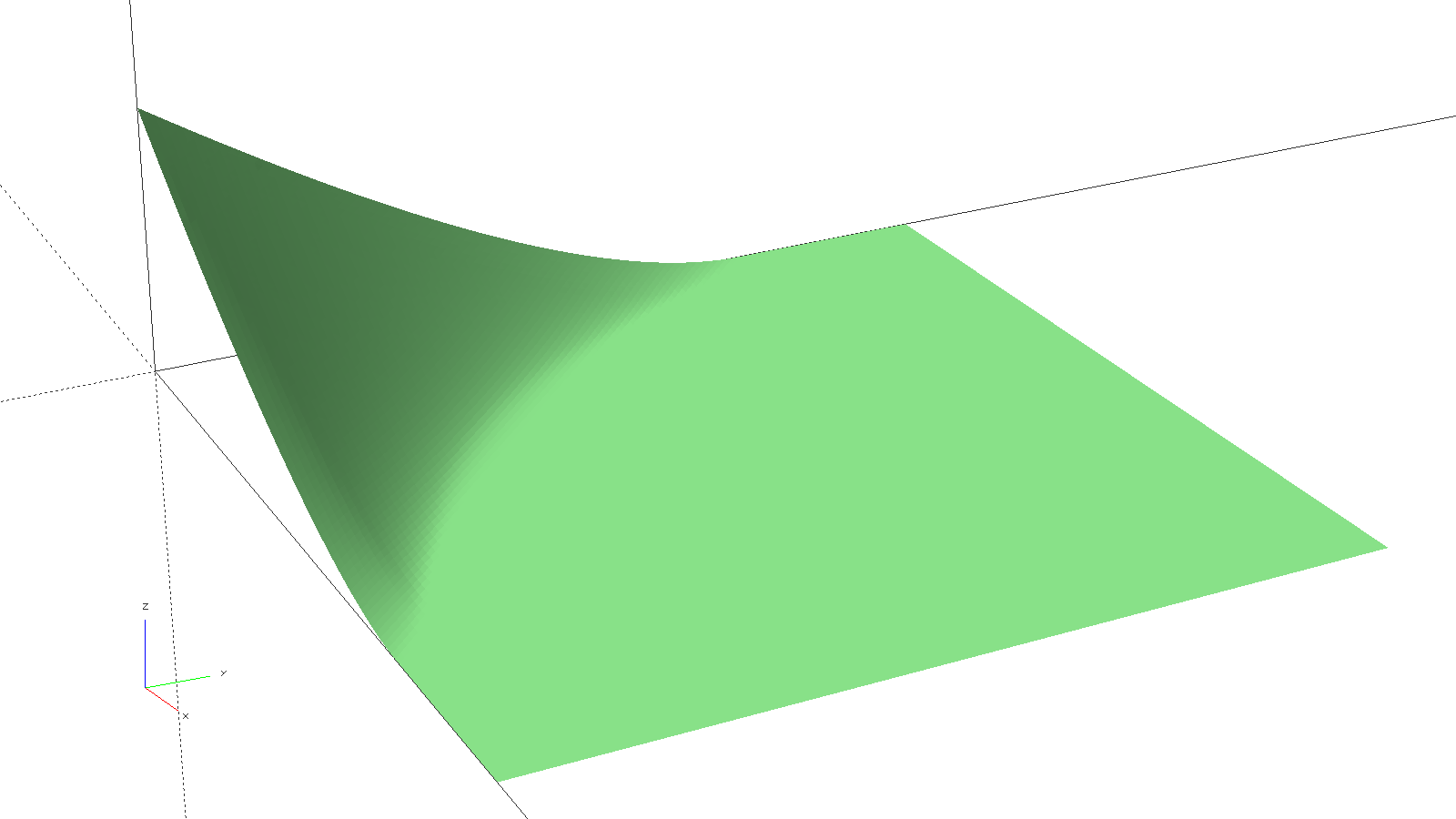}\\  $p=0.33$
\end{minipage}
\par
\begin{minipage}{0.33\linewidth}\centering
  \includegraphics[width=\textwidth]{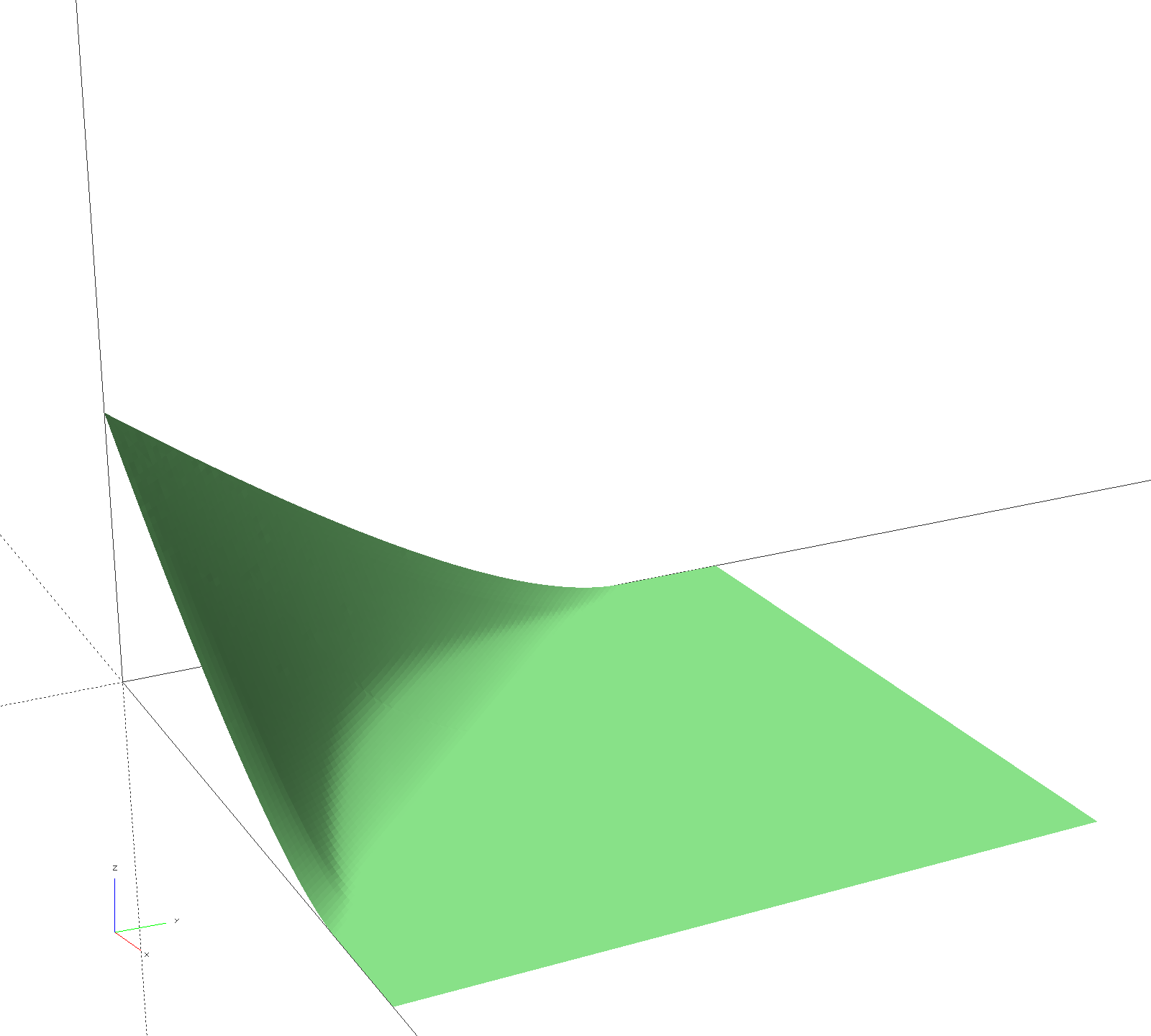}\\  $p=0.35$
\end{minipage}\kern -10pt
\begin{minipage}{0.33\linewidth}\centering
  \includegraphics[width=\textwidth]{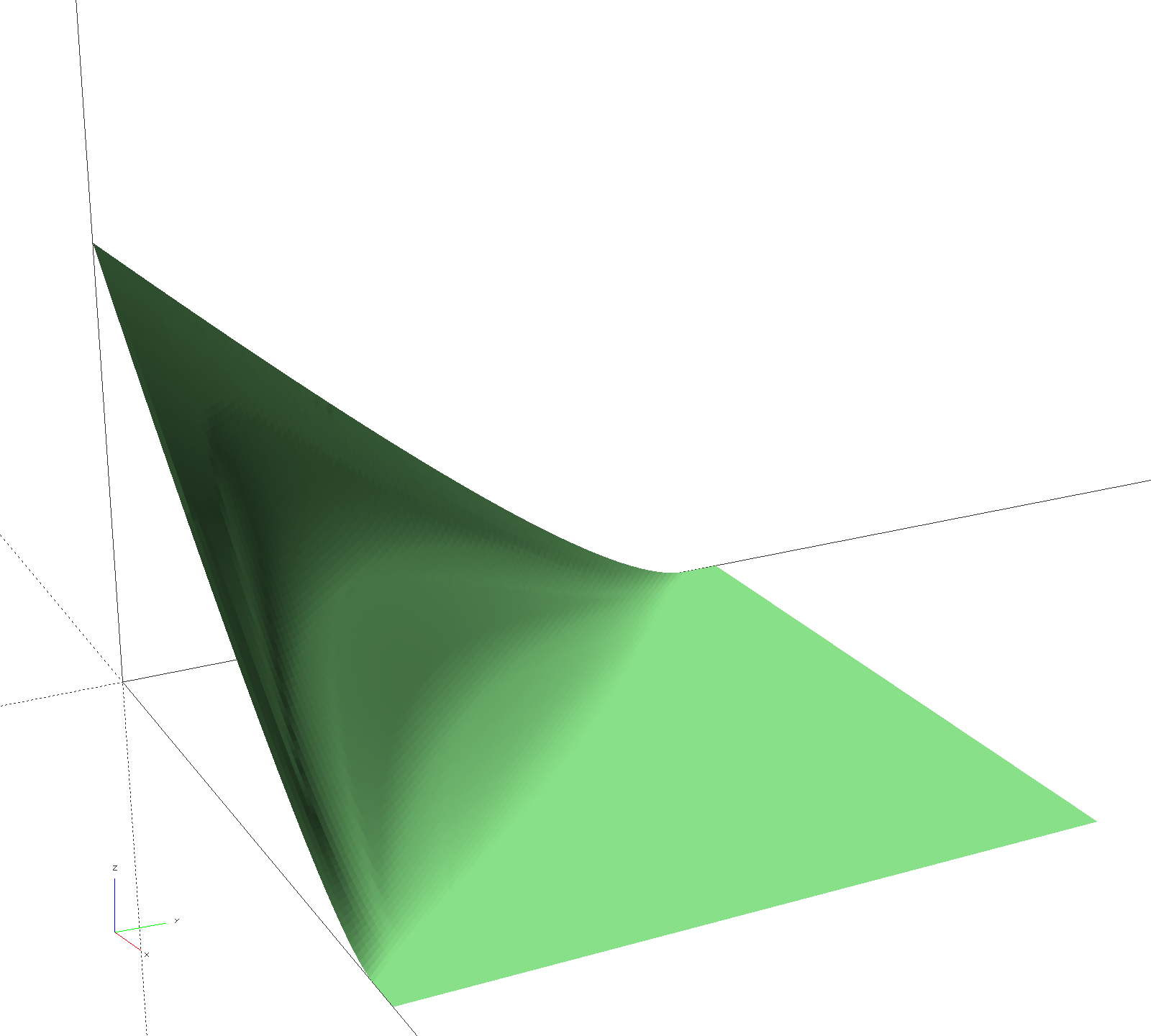}\\  $p=0.4$
\end{minipage}\kern -10pt
\begin{minipage}{0.33\linewidth}\centering
  \includegraphics[width=\textwidth]{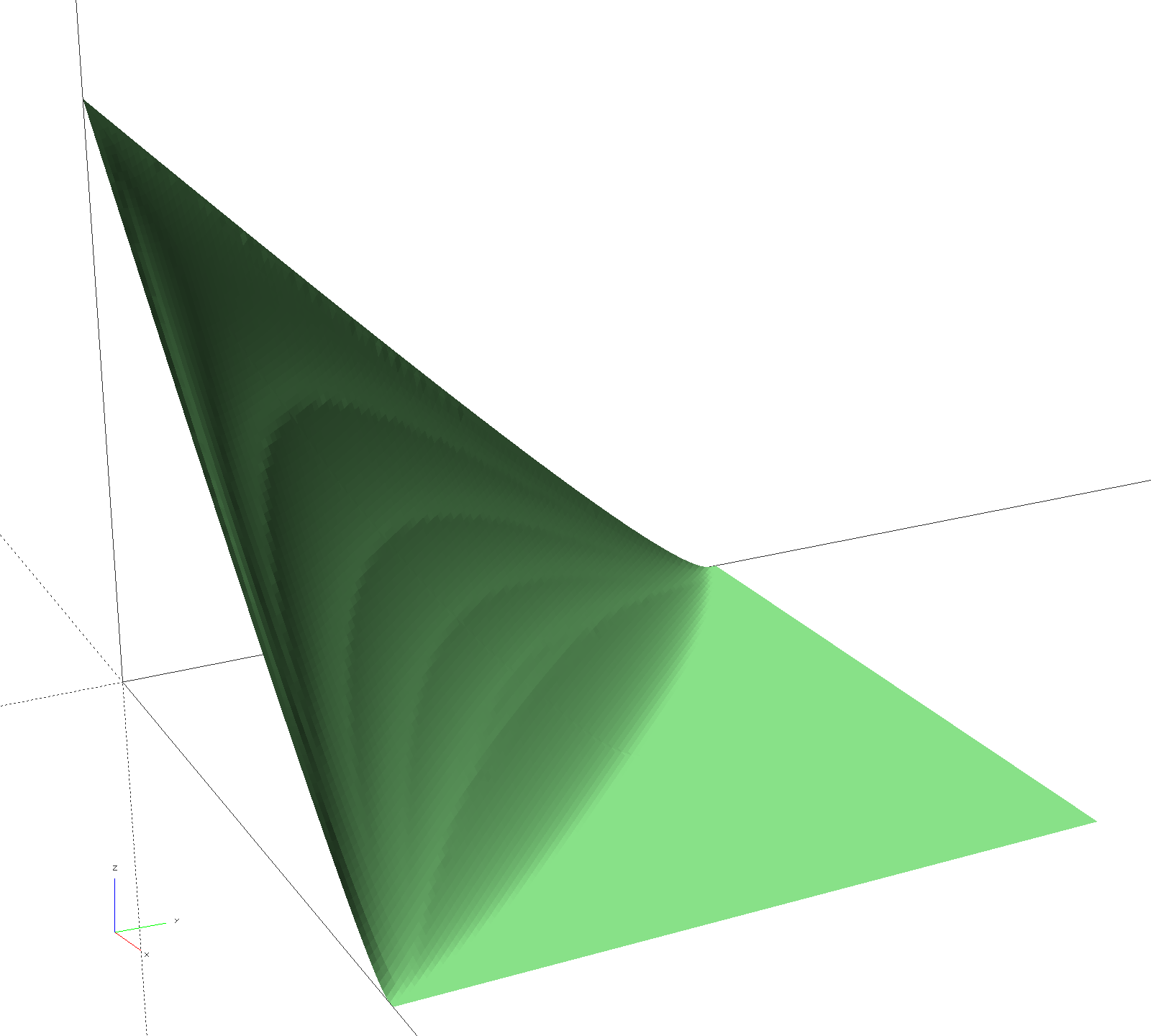}\\  $p=0.45$
\end{minipage}
\caption{Lower envelope of the Ingleton region for symmetric binary
erasure channels.}\label{fig:abc}
\end{figure}

\begin{figure}[htb]
\centering
\includegraphics[width=0.6\linewidth]{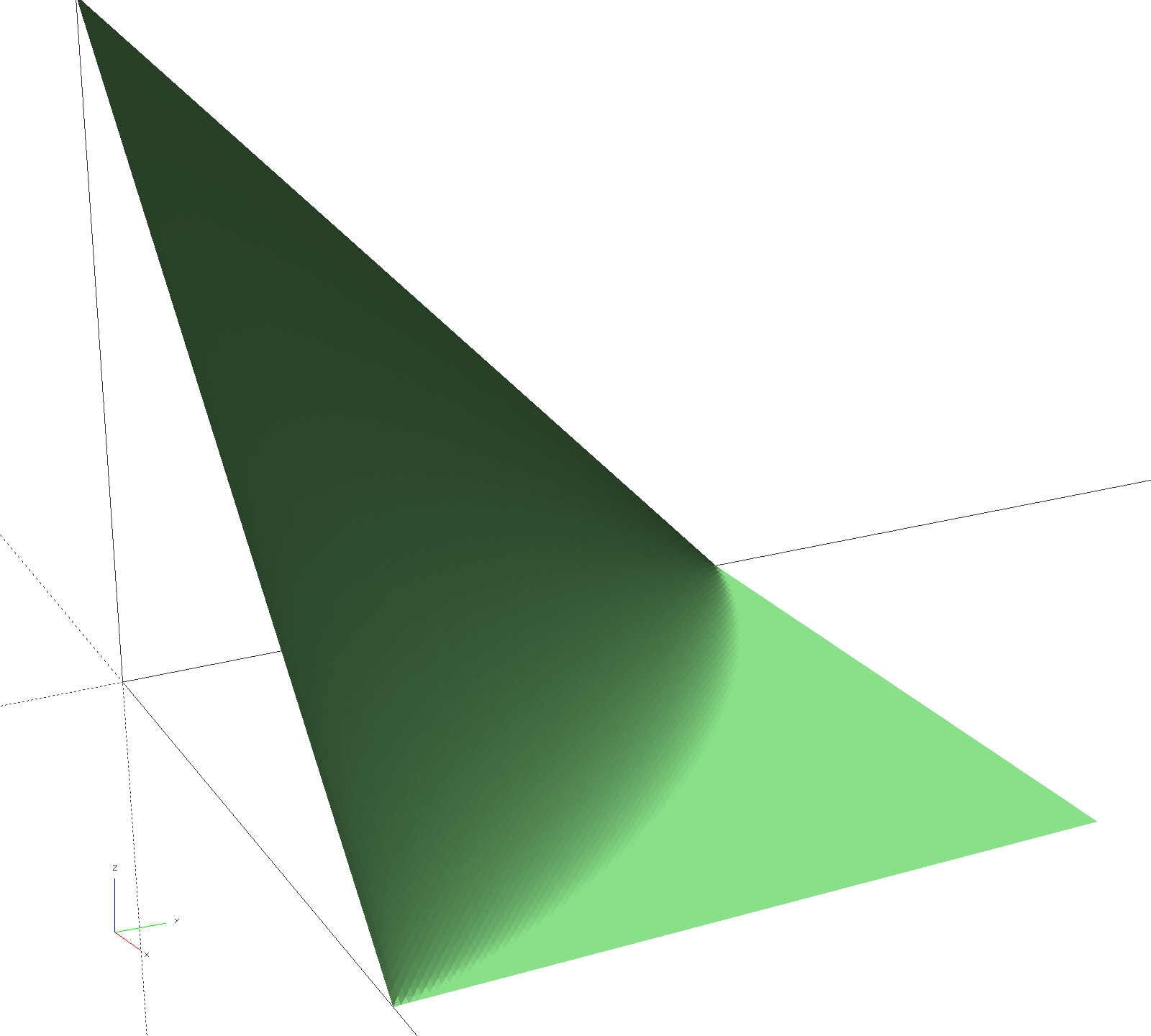}%
\caption{The lower envelope for the $p=0.5$ channel.}\label{fig:g}
\end{figure}

Results of the numerical optimization are shown in Figures \ref{fig:abc} and
\ref{fig:g}, illustrating the surface $z_p(x,y)$ for different values of
$p$. The images are scaled so that the corresponding $r=\I(a,b)$ values are
the same. As $p$ grows from $1/4$ to $1/2$, the corner at $(0,0)$ rises
from $0$ to $r$. The boundary of the $z=0$ base is initially convex; later it changes to a
concave curve. As $p$ approaches $1/2$, the surface has more and more smooth
strips that are joined by creases. The computations also indicated that as $p$
approaches $1/2$, the optimal distribution near the $z=0$ base must have
larger and larger alphabet sizes for the auxiliary variables $c$ and $d$.

The surface for the $p=0.5$ case is shown separately in Figure \ref{fig:g}.
The $x=0$ and $y=0$ edges are straight lines connecting the points $\<0,r,0\>$,
$\<0,0,r\>$ and $\<r,0,0\>$ and rising at an angle of $45^\circ$. The flat $z=0$
part has a concave edge. In contrast to the $p=0.5-\eps$ case, all extremal
distributions could be chosen to be binary with only four positive atoms:
\begin{equation*}\begin{array}{ccccc}
 a & b & c & d & \text{prob} \\[2pt]\hline
 0 & 1 & 0 & 0 & 3/2-\alpha-\beta\\
 0 & 1 & 0 & 1 & \alpha-1/2\text{\quad}\\
 0 & 1 & 1 & 0 & \beta-1/2\text{\quad}\\
 1 & 0 & 1 & 1 & 1/2\text{\quad\qquad}
\end{array}\end{equation*}
with both $\alpha$ and $\beta$ in $[1/2,1]$. Observe that $\alpha=\Prob(d{=}1)$
and $\beta=\Prob(c{=}1)$; moreover, since $b=1-a$, using the $\ent(\cdot)$
notation from (\ref{eq:entdef}),
\begin{align*}
  x &= \I(a,b\|c) = \H(a,b\|c) = \ent(\beta-1/2)+ \ent(1/2) - \ent(\beta), \\
  y &= \I(a,b\|d) = \H(a,b\|d) = \ent(\alpha-1/2)+\ent(1/2)-\ent(\alpha).
\end{align*}
The map $\beta\mapsto x$ is a strictly increasing bijection from $[1/2,1]$ to
$[0,r]$; thus $\beta$ and $\alpha$ can be recovered from $x$ and $y$,
respectively. The auxiliary variables $c$ and $d$ are independent exactly when
\begin{equation*}
    \Prob(0,0)\Prob(1,1)=\Prob(0,1)\Prob(1,0),
\end{equation*}
which simplifies to $\alpha \beta=1/2$. Combined with the monotonicity of
$z(x,y)$, any $(x,y)$ with $\alpha\beta>1/2$ dominates coordinatewise a
point of the curve $\alpha\beta=1/2$, where $z=0$, hence $z=0$ there, too.
Therefore,
\begin{equation*}
  \hat z(x,y) = \begin{cases} 
            h(\alpha)+h(\beta)-\H(c,d) & \text{ if } \alpha\beta\le 1/2, \\
            0 & \text{ if } \alpha\beta > 1/2
\end{cases}
\end{equation*}
is an upper bound for the lower envelope $z(x,y)$. 
Note that $\alpha\beta\le 1/2$ automatically implies $\alpha+\beta\le 3/2$.
Based on extensive numerical computations, we state the following.
\begin{Conjecture}\label{conj:half}
The lower envelope of the Ingleton region $\mathcal W_{1/2}$ is given by the
formula $\hat z(x,y)$, and is attained by the corresponding four-atom
distributions above.
\end{Conjecture}

For this particular distribution, the stabilized Ingleton region $\mathcal
W^*_{1/2}$ can be computed exactly.

\begin{Claim}\label{claim:stabilized-12}
$\mathcal W^*_{1/2}$ is bounded from below by the triangles $\<0,r,0\>$,
$\<0,0,r\>$, $\<r,0,0\>$, and $\<r,0,0\>$, $\<0,r,0\>$, $\<r,r,0\>$.
\end{Claim}
\begin{proof}
All  vertices of the triangles are in $\mathcal W_{1/2}\subseteq\mathcal
W^*_{1/2}$, and $\mathcal W^*_{1/2}$ is convex by Theorem~\ref{thm:wstar-convex}; thus it suffices to show that every point in $\mathcal
W^*_{1/2}$ satisfies $x+y+z\ge r=\I(a,b)$. Choosing $w$ identical to $a$,
we have
\begin{equation*}
   \I(a,w\|b) = \I(b,w\|a) = \I(a,b\|w) = 0,
\end{equation*}
thus $\Et(a,b)=0$ (see Section~\ref{subsec:ening}), and then $\Et(a^n,b^n)=0$
as well. By the MMRV entropy inequality \cite{MMRV} (\ref{eq:en-in}),
\begin{equation*}
  \ingsc(a^n,b^n) = \Et(a^n,b^n)+\ingsc(a^n,b^n) \ge \I(a^n,b^n)=n\cdot r,
\end{equation*}
as required.
\end{proof}

For this distribution the stabilized envelope $z^*$ is the convex hull of
$z$. Indeed, $z^*\le\conv(z)$ holds in general (Section~\ref{sec:defs}). In
the other direction, the points $\<0,0,r\>$, $\<r,0,0\>$, $\<0,r,0\>$ and
$\<r,r,0\>$ are in $\mathcal W_{1/2}$, as $z(0,0)=\log 2-h(1)=r$, so
$\conv(z)$ is at most the function whose graph consists of the two triangles
of Claim~\ref{claim:stabilized-12}, which is $z^*$.

The zero part of the lower envelope of $\mathcal
W^*_{1/2}$ is the triangle $x+y\ge r$, while, according to Conjecture~\ref{conj:half},
the zero part of the lower envelope of $\mathcal W_{1/2}$ is bounded by the
concave curve $\alpha\beta=1/2$, which lies strictly inside this triangle
except for its endpoints $(r,0)$ and $(0,r)$. Thus Conjecture~\ref{conj:half}
implies the following weaker statement, which might be easier to prove.

\begin{Conjecture}\label{conj:stab}
$\mathcal W_{1/2}\ne\mathcal W^*_{1/2}$, that is, stabilizing strictly
enlarges the Ingleton region of the $p=1/2$ erasure
distribution.\footnote{
After submitting this paper, we were informed by T.~Correia \cite{correia}
and, independently, by S.~Riis (Queen Mary University of London) that they
had settled this conjecture in the affirmative.}
\end{Conjecture}


\section{The Ingleton score of the necklace distribution}\label{sec:ing-necklace}

Computer optimizations to determine the Ingleton score, as defined in Section
\ref{subsec:ening}, not only for $n=4$ but also for other necklace
distributions with even $n$, indicated an interesting pattern. This section
describes the pattern found and the resulting upper bounds on the Ingleton
score of these distributions. For $n=4$, none of the extensive
computations, taking several thousand CPU hours, gave a lower Ingleton
value, and we conjecture that the value $\log(4/5)$ obtained below is the
Ingleton score of the $n=4$ necklace distribution (see
Conjecture~\ref{conj:n4}). For larger $n$, the
cautionary history of the four-atom conjecture \cite{DFZ11}, together with
the behavior described at the end of this section, prevents us from stating
a similar conjecture.

Recall from Section \ref{sec:necklace} that in the $n$-necklace distribution
variables $a$ and $b$ take integer values from $0$ to $n-1$, where $n\ge 4$ is
an even integer. Their joint distribution
is such that $\Prob(a,b)=1/(2n)$ if $a=b$ or $a+1\een b$, and $0$ otherwise.
Here $\een$ means equality modulo $n$. Consequently, both $a$ and $b$ take $n$ values
with equal probability, and $ab$ takes $2n$ values with equal
probability. Thus,
\begin{equation*}
   \H(a)=\H(b)=\log n, ~~\text{ and } ~~ \H(ab)=\log(2n).
\end{equation*}
Next we describe the auxiliary variables $c$ and $d$ that provided the lowest
Ingleton value found.

\subsection{Auxiliary variables}

Variables $c$ and $d$ also take values from $0$ to $n-1$. The joint distribution
of $abcd$ is defined as follows. Let $k=n/2$ (since $n\ge4$ is even, this is an
integer at least $2$), and choose the non-negative
probabilities $p_0$ through $p_{k-1}$ so that their sum is $1/(2n)$. The
conditional distribution of $(c,d)$ given $(a,b)$ is given below.
\begin{itemize}
\item Case $a=b$. For $0\le i$, $(c,d)\een(a+i,b-i)$ has probability
$p_{2i}$, and $(c,d)\een(a-1-i,b+1+i)$ has probability $p_{2i+1}$ as long as
$p_{2i}$ and $p_{2i+1}$ are defined.
\item Case $a+1\een b$. For $0\le i$, $(c,d)\een(a-i,b+i)$ has probability
$p_{2i}$, and $(c,d)\een(a+1+i,b-1-i)$ has probability $p_{2i+1}$,
provided that the corresponding probability is defined.
\end{itemize}
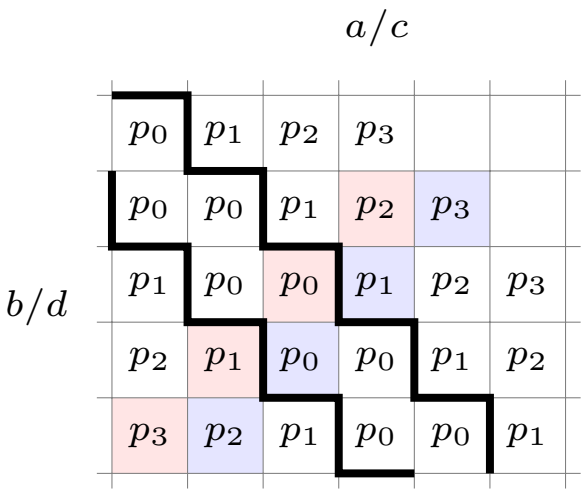
\begin{figure}[thb]
\centering
\begin{tikzpicture}[scale=0.5]
\begin{scope}[color=red!50,opacity=0.2]
\foreach \x/\y in {-1/0,0/1,1/2,2/3}{
  \fill (\x,\y) rectangle (\x+1,\y+1);
}
\end{scope}
\begin{scope}[color=blue!50,opacity=0.2]
\foreach \x/\y in {0/0,1/1,2/2,3/3}{
  \fill (\x,\y) rectangle (\x+1,\y+1);
}
\end{scope}
\draw[step=1,help lines](-1.2,-0.2) grid (5.2,5.2);
\draw[line width=1.5pt] 
(-1,5)--(0,5)--(0,4)--(1,4)--(1,3)--(2,3)--(2,2)--(3,2)--(3,1)--(4,1)--(4,0)
(-1,4)--(-1,3)--(0,3)--(0,2)--(1,2)--(1,1)--(2,1)--(2,0)--(3,0);
\foreach \x/\y in {-1/4,-1/3,0/3,0/2,1/2,1/1,2/1,2/0,3/0}{
  \draw (\x+0.5,\y+0.5) node{$\scriptstyle p_0$};
}
\foreach \x\y in {-1/2,0/1,1/0,0/4,1/3,2/2,3/1,4/0}{
  \draw (\x+0.5,\y+0.5) node {$\scriptstyle p_1$};}
\foreach \x\y\z in {-1/1/1,0/0/1,1/4/-1,2/3/-1,3/2/-1,4/1/-1}{
  \draw(\x+0.5,\y+0.5) node {$\scriptstyle p_2$};
}
\foreach \x/\y/\z in {-1/0/2,2/4/-2,3/3/-2,4/2/-2} {
  \draw(\x+0.5,\y+0.5) node {$\scriptstyle p_3$};
}
\draw (2.5,5.9) node {$\scriptstyle a/c$};
\draw (-2,2.2) node {$\scriptstyle b/d$};
\end{tikzpicture}
\caption{The $(c,d)$ distribution.}\label{fig:distr}
\end{figure}%
For illustration, consider first the case $a=b=3$ (see the red cells in
Figure \ref{fig:distr}). For $n=6$ the non-zero conditional
$(c,d)$ probabilities are
\begin{equation*}
   \Prob(c{=}3,d{=}3)=p_0, ~~\Prob(c{=}4,d{=}2)=p_2, ~~\Prob(c{=}2,d{=}4)=p_1.
\end{equation*}
For $n=8$, we additionally have $\Prob(c{=}5,d{=}1)=p_3$.

In the case $a=3$, $b=4$ and $n=6$ (blue cells), the corresponding
conditional probabilities are
\begin{equation*}
   \Prob(c{=}3,d{=}4)=p_0,~~\Prob(c{=}2,d{=}5)=p_2, ~~\Prob(c{=}4,d{=}3)=p_1.
\end{equation*}
For $n=8$, the additional non-zero case is $\Prob(c{=}5,d{=}2)=p_3$.

Recall that $\ent(x)$ denotes the function $-x\log x$. The
identity $\ent(xy)=x\ent(y)+y\ent(x)$ will be used tacitly.

Both $a$ and $b$ take $n$ values with equal probability, and their joint distribution
takes $2n$ values with equal probability:
\begin{equation}\label{eq:1}
  \H(a)=\H(b)=n\ent(1/n), \quad \H(ab)=2n\ent({1/(2n)}).
\end{equation}
Each of the possible $n^2$ values of $(c,d)$ is taken exactly once; the same
holds for the marginals $abc$ and $abd$. Therefore,
\begin{equation}\label{eq:2}
  \H(cd)=\H(abc)=\H(abd) = 2n\sum_{i=0}^{k-1} \;\ent(p_i).
\end{equation}
The formula for the common entropies of $ad$ and $bc$
depends on whether $k=n/2$ is odd (top line) or even (bottom line):
\begin{equation}\label{eq:3}\begin{array}{l}
 2n\,\ent(p_0\m+p_1)+2n\,\ent(p_2\m+p_3)+\cdots+2n\,\ent(p_{k-3}\m+p_{k-2})+
      2n\,\ent(p_{k-1}),\\[5pt]
 2n\,\ent(p_0\m+p_1)+2n\,\ent(p_2\m+p_3)+\cdots+2n\,\ent(p_{k-2}\m+p_{k-1}).
\end{array}\end{equation}
Similarly, the common entropies of $ac$ and $bd$
for odd and even $k$ are
\begin{equation}\label{eq:4}\begin{array}{l}
n\,\ent(p_0\m+p_0)+2n\,\ent(p_1\m+p_2)+\cdots+2n\,\ent(p_{k-2}\m+p_{k-1}),\\[5pt]
n\,\ent(p_0\m+p_0)+2n\,\ent(p_1\m+p_2)+\cdots+2n\,\ent(p_{k-3}\m+p_{k-2})+
   2n\,\ent(p_{k-1}),
\end{array}\end{equation}
respectively. 

\subsection{The Ingleton value of the family}
Substituting the corresponding values from equations (\ref{eq:1})--(\ref{eq:4})
into the Ingleton expression (\ref{eq:ing}) for the $abcd$ distribution
above, one gets
\begin{align}\label{eq:5}
 \ing(abcd) &=-2n\,\ent(1/n)+2n\,\ent({1/(2n)}) -6n\sum_{i=0}^{k-1}\;\ent(p_i) +{} \\
    &{~~~~} + 4n\sum_{i=0}^{k-2}\;\ent(p_i\m+p_{i+1})+2n\,\ent(p_0\m+p_0)+
          4n\,\ent(p_{k-1}).\notag
\end{align}
Introducing $x_i\eqdef 2n\cdot p_i$, and $x_k\eqdef 0$, we have $\sum_{i=0}^k x_i=1$. 
Using the decomposition formula for $\ent(xy)$, this expression can be rewritten as
\begin{equation}\label{eq:6}
 \ing = -3\sum_{i=0}^{k-1}\;\ent(x_i) + 2\sum_{i=0}^{k-1}\;\ent(x_i\m+x_{i+1})
    +\ent(x_0\m+x_0)-\ent(2).
\end{equation}
Since the domain $D$ of this expression, as defined by the constraints
$x_i\ge 0$, $x_k=0$, $\sum_{i=0}^k x_i=1$, is compact and $\ing$ is
continuous there, the minimum is attained at some point. This minimum provides
our upper bound on the Ingleton score of the $n$-necklace distribution.

\subsection{Minimizing over the family}

First we remark that the minimal value of $\ing$ is attained at an internal
point of $D$. To see this, consider the partial derivatives:
\begin{equation*}
  \frac{\partial\ing}{\partial x_i} =
    -1+3\log x_i-2\log(x_{i-1}+x_i)-2\log(x_i+x_{i+1})
\end{equation*}
for $i>0$, and
\begin{equation*}
   \frac{\partial\ing}{\partial x_0} =
    -1+3\log x_0-2\log(x_0+x_1) -2\log(x_0+x_0).
\end{equation*}
Thus $\partial\ing/\partial x_i$ is finite for $x_i>0$.
If $x_0=\cdots=x_i=0$ and $x_{i+1}>0$, then $\partial\ing/\partial x_i=-\infty$,
while $\partial\ing/\partial x_{i+1}$ is finite, thus one can transfer
some small (positive) amount from $x_{i+1}$ to $x_i$ while decreasing the
value of $\ing$. Similarly, if $x_i$ is strictly positive while
$x_{i+1}=\cdots=
x_{k-1}=0$, then $\partial\ing/\partial x_i$ is finite and $\partial\ing
/\partial x_{i+1}=-\infty$; thus transferring a small amount from $x_i$ to
$x_{i+1}$ decreases $\ing$.

Consequently, the minimal value of (\ref{eq:6}) is attained at some interior
point. According to the Lagrange multiplier method
\cite{lagrmult}, the simple linear constraint $\sum_i x_i=1$ implies
that at an interior
local minimizer all partial derivatives $\partial\ing/ \partial x_i$ have
the same value:
\begin{equation}\label{eq:8}
 \frac{(x_{i-1}+x_i)^2(x_i+x_{i+1})^2}{x_i^3} = \mbox{const}
 ~~~~0\le i<k
\end{equation}
with the convention that $x_{-1}=x_0$ and $x_k=0$. For $k=2$ (the
$n=4$ necklace)
the system (\ref{eq:8}) can be solved directly,
resulting in a unique solution $x_0=4/5$ and $x_1=1/5$. The corresponding
Ingleton value is ${\ing\,}_4=\log(4/5)$, which is approximately $-0.223143$
(in nats). This agrees with the lower envelope computed in
Section~\ref{subsec:result}: there, measured in bits, the minimum of $x+y+z$ over the
grid, that is, the estimate of the Ingleton entanglement $\ingsc(a,b)$, is
attained
at $x=y=0.2$, and it equals $1+\log_2(4/5)=0.6780719\ldots$,
which is $\I(a,b)=1$ plus the above Ingleton value measured in bits.

\begin{Conjecture}\label{conj:n4}
The Ingleton score of the $n=4$ necklace distribution is $\log(4/5)$.
\end{Conjecture}

\begin{figure}
    \centering
    \includegraphics[width=0.95\linewidth]{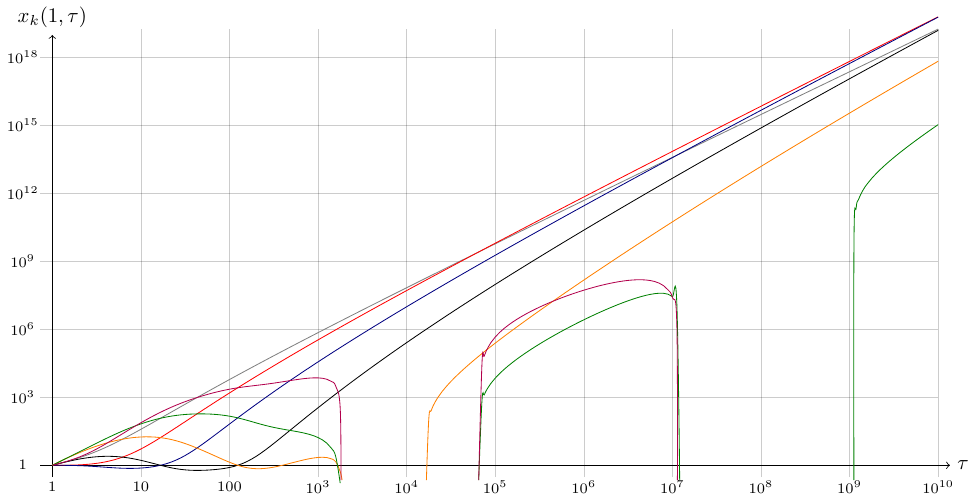}
    \caption{Plot of $x_k(1,\tau)$, on a logarithmic scale, in the range $1\le
    \tau\le 10^{10}$ for $k=4$ (gray), $k=5$ (red), $k=6$ (blue), $k=7$ (black),
    $k=8$ (orange), $k=9$ (green) and $k=10$ (purple).}
    \label{fig:xk1}
\end{figure}

For $k>2$, we seek a numerical solution to (\ref{eq:8}). 
Observe that the first two values $x_{-1}=x_0=\sigma$ and $x_1=\tau$ determine all
subsequent members of the sequence $x_2$, $x_3$, \dots, as long as these
elements are positive. The elements of this sequence generated from $\sigma$
and $\tau$ are denoted by $x_j(\sigma,\tau)$.
Multiplying $\sigma$ and $\tau$ by the same positive $\lambda$ also multiplies
further elements of the sequence by $\lambda$, that is,
\begin{equation*}
  x_j(\lambda\sigma,\lambda\tau)=\lambda\,x_j(\sigma,\tau) \quad
  \text{ for } \lambda >0.
\end{equation*}
Consequently we can set $\sigma=1$, and it suffices to find a positive $\tau_k$
 such that
\begin{itemize}
\item $x_k(1,\tau_k)=0$, and
\item $x_j(1,\tau_k) >0$ when $1<j<k$.
\end{itemize}
Denoting the sum $\sum_{j=0}^{k-1} x_j(1,\tau_k)$ by $s_k$, the numbers
$x_j(1,\tau_k)/s_k$ provide a solution of (\ref{eq:8}), and then an estimate
on the Ingleton score of the $n$=$2k$-necklace distribution.
High-precision numerical computation gave the increasing sequence
$\tau_2=0.25$, $\tau_3$, $\tau_4$, \dots{} of solutions of $x_k(1,\tau_k)=0$.
The differences between consecutive values, and between the resulting
Ingleton values $\ing\mkern1mu_k$ (in nats), are as follows:
\begin{equation*}\def\i{{\ing\mkern 1mu}}
\begin{array}{r@{\;=\;}l@{\qquad}r@{\;=\;}l}
          \tau_2  & 0.25        &\i_2&-0.223143 \\
   \tau_3-\tau_2  & 2.36083{\cdot}10^{-2}  &\i_2-\i_3& 8.844611{\cdot}10^{-3}\\
   \tau_4-\tau_3  & 1.10224{\cdot}10^{-4}  &\i_3-\i_4& 1.923574{\cdot}10^{-5} \\
   \tau_5-\tau_4  & 8.55248{\cdot}10^{-10} &\i_4-\i_5& 7.434994{\cdot}10^{-11} \\
   \tau_6-\tau_5  & 2.52113{\cdot}10^{-20} &\i_5-\i_6& 1.095852{\cdot}10^{-21} \\
   \tau_7-\tau_6  & 1.09536{\cdot}10^{-41} &\i_6-\i_7& 2.380587{\cdot}10^{-43} \\
   \tau_8-\tau_7  & 1.03384{\cdot}10^{-84} &\i_7-\i_8& 1.123437{\cdot}10^{-86}
\end{array}
\end{equation*}
With each step the difference is approximately squared, yielding an almost
invisible improvement by $k=8$. For larger values of $k$ the sequence
$x_k(1,\tau)$ behaves quite
erratically, similar to a chaotic system. This behavior is clearly seen in
Figure~\ref{fig:xk1}, which plots the functions $x_k(1,\tau)$ in the range
$1\le\tau\le 10^{10}$ for $k$ between $4$ and $10$. The figure thus
shows the behavior of the sequence for large initial values $x_1=\tau$,
rather than near the roots $\tau_k$ found above, which all lie between $0.25$
and $0.274$.
The function $x_k(1,\tau)$ is asymptotically $\tau^{2-1/2^{k-1}}$ for
$\tau\gg2^{2^k}$, as indicated by the straight-line tails on the
logarithmic scale. Starting from $k=8$, the function $x_k(1,\tau)$ has
additional zeros, and the graph has peaks; the behavior seems to be chaotic.
For those necklaces we expect other auxiliary distributions to yield lower
Ingleton values.


\section{Conclusions}\label{sec:conc}

We introduced the Ingleton region of a pair of jointly distributed random
variables. When the primary pair is fixed, the Ingleton expression
depends on the two remaining auxiliary variables only through two
conditional and one unconditional mutual information terms; the Ingleton
region is the set of these triplets as the auxiliary variables vary. It is
the analogue, for the Ingleton expression, of the tension region of
Prabhakaran and Prabhakaran. We also defined the stabilized Ingleton region,
obtained from independent copies of the pair after normalization. We
proved some general properties of these regions: they are symmetric, their
lower boundaries are monotone, vanish along two edges and decrease toward
these edges at a controlled rate, and are continuous
on the whole domain. While the Ingleton region
itself need not be convex, the
stabilized Ingleton region is always convex.

The main part of the paper is computational. Computing a single boundary
point of the Ingleton region is a non-convex optimization problem in which
the alphabet sizes of the auxiliary variables are not known in advance, the
optimal distributions have many zero probabilities, and the entropy terms
are singular exactly where these zeros are. For the necklace distribution on
eight beads, where the two fixed variables are the endpoints of a uniformly
chosen edge of an eight-cycle, a first approximation by gradient descent
produced a rough surface, a sign of a landscape with many local minima. A
dedicated optimization method, designed to overcome these difficulties,
then produced explicit auxiliary distributions for every point of a fine
grid. These distributions are publicly available, so every computed value
can be checked independently as an upper bound on the true boundary. The
computed lower boundary surface is neither convex nor concave. It has a crease along the
diagonal and further creases next to it, its flat zero part extends beyond
the diagonal like a wave, and it decreases like $x\log x$ along the coordinate axes.
On a part of the diagonal the computed values coincide with a simple
expression in the binary entropy function, and we conjecture that they are
exact there (Conjecture~\ref{conj:diag}). The optimal auxiliary distributions, which use up to ten
letters, can be described, up to symmetries, by a few continuous features;
one of their principal components shows a pattern strikingly similar to
that of the creases of the surface, indicating that the creases reflect
changes in the structure of the optimal distributions.

The same method was applied to symmetric binary erasure distributions.
Depending on the parameter, the lower boundary ranges from the identically
zero surface to one consisting of many smooth strips joined by creases, and
near the extreme parameter value the optimal auxiliary variables need larger
and larger alphabets. Together with the necklace computations, this suggests
that, unlike in the case of the tension region, no bound on the alphabet
sizes of the auxiliary variables suffices to describe the Ingleton region.
In the extreme case $p=1/2$ all extremal points seem to be provided by
binary auxiliary variables with only four atoms, which gives a conjectured
explicit description of the Ingleton region (Conjecture~\ref{conj:half}).
The stabilized region of the same distribution, on the
other hand, was determined exactly, and it is the convex hull of the
Ingleton region.
Conjecture~\ref{conj:half} implies that the two regions are different, that
is, stabilization strictly enlarges the Ingleton region
(Conjecture~\ref{conj:stab}). Finding further distributions for which the
two regions differ, and deciding for which pairs they coincide, remain open
problems.

An entropy inequality of Makarychev, Makarychev, Romashchenko and
Vereshchagin implies an uncertainty relation: the entanglement of a pair
(the lowest point of its tension region in the direction of the main
diagonal) and its Ingleton entanglement (the lowest point of its Ingleton region in
the same direction) together are at least the mutual information of the
pair. It is an intriguing open problem to characterize the pairs for which
equality holds, or even to estimate the gap for concrete pairs such as the
necklace distributions.

Finally, we gave an explicit family of auxiliary distributions for the
necklace distributions with even $n$, which provides an upper bound on their
Ingleton score. For the necklace on eight beads this bound has a simple
closed form, extensive computations did not find a lower value, and we
conjecture that it is the Ingleton score of this pair
(Conjecture~\ref{conj:n4}). For longer necklaces
the improvement provided by the family shrinks doubly exponentially, while
the equations determining its best member behave chaotically and acquire
additional solutions. This strongly suggests that the pattern does not give
the Ingleton score of longer necklaces, and that other auxiliary
distributions are needed there.

We stress which of our results are proved and which are not. Proved are the
general properties of the regions (Claims~\ref{claim:w1}
and~\ref{claim:w2} and their consequences, including continuity), the
convexity of the stabilized region (Theorem~\ref{thm:wstar-convex}), the
value $z(0,0)=r$ for necklaces (Claim~\ref{claim:n-l-h}), the claims of
Section~\ref{sec:examples} on erasure distributions, including the exact
stabilized region for $p=1/2$, and the upper bounds on the Ingleton score
given by the explicit family of Section~\ref{sec:ing-necklace}. Every
computed point of the necklace surface is a certified upper bound. All
other statements, namely the shape of the lower boundary (its non-convexity
and its creases), the precision of the computed surface, the need for
unbounded alphabets, and Conjectures~\ref{conj:diag}--\ref{conj:n4}, rest on
numerical evidence only. The main limitation of the numerical part is the
lack of certified lower bounds; rigorous lower bounds come only from
information inequalities, Shannon and non-Shannon type
\cite{ZhY.ineq,MMRV}, and these depend on very few parameters of the pair
$(a,b)$.

Finally, we indicate some broader implications for information theory. Many
quantities in information theory are optimizations over auxiliary random
variables, and it is a recurring question whether such a quantity has a
single-letter description or whether a limit over independent copies is
needed. The Ingleton region provides a clean geometric instance of this
question: its stabilized version is always convex, while the region itself
is, according to our computations, generally not. For the erasure
distribution with $p=1/2$ stabilization changes the region, but only up to
taking the convex hull. Second, the standard way of bounding auxiliary
alphabet sizes, the support lemma, works when the quantities involved are
averages over the values of a single auxiliary variable; for two interacting
auxiliary variables it gives only the conditional bounds of
Section~\ref{subsec:why}. Our numerical results suggest that this is not
merely a weakness of the method. Third, the difficulties described in
Section~\ref{subsec:why}, namely singularities on the boundary of the
simplex, unknown supports and degenerate minimizers, are shared by other
non-convex entropy optimization problems, and the techniques of
Section~\ref{subsec:tricks} may be useful there as well. Fourth, the
uncertainty relation (\ref{eq:en-in}) shows that the Ingleton score of a
pair is at least $-\Et(a,b)$; in particular, no extension of a pair whose
mutual information is fully extractable violates the Ingleton inequality.
As Ingleton violation measures how far a distribution is from being
linearly representable, the Ingleton region of a pair describes how much
room its extensions leave for non-linear structures, which are the source
of the advantage of non-linear codes in network coding and secret sharing
\cite{hassibi}.

As many of our results on the shape of the Ingleton region are
numerical, a number of questions remain open. Can the creases and the diagonal
values of the necklace surface be explained theoretically?
 Can the logarithmic slope of the lower boundary along the coordinate
axes be proved? Can certified lower bounds be computed for the lower
boundary? Is there a pair for which unbounded alphabet sizes can be proved
to be necessary? For which pairs do the Ingleton region and its stabilized
version coincide?  Is the stabilized envelope $z^*$ always the convex
hull of $z$? And what does the Ingleton region look like for the necklace
distributions with odd $n$, which already in our initial research showed
a markedly different structure?

\vspace{6pt} 

\funding{%
The research reported in this paper was partially supported by the ERC
Advanced Grant ERMiD.}

\dataavailability{The witness distributions for the $401\times401$
grid described in Section~\ref{subsec:result} are openly available in
Zenodo at \url{https://doi.org/10.5281/zenodo.24690985}, see
\cite{w401K-data}.}



\begin{thebibliography}{99}
\rightskip=0pt plus 25pt minus 10pt
\parfillskip=0pt plus 1fil
\tolerance=1500
\emergencystretch=3em
%
\bibitem{tensorflow}
M.~Abadi et al.\ (2016),
TensorFlow: a system for large-scale machine learning.
In: \emph{Proc.\ 12th USENIX Symposium on Operating Systems Design and
Implementation (OSDI'16)}, pp.~265--283.
%
\bibitem{arimoto}
S.~Arimoto (1972),
An algorithm for computing the capacity of arbitrary discrete memoryless
channels.
\emph{IEEE Trans.\ Inform.\ Theory} {\bf 18}(1) 14--20.
\url{https://doi.org/10.1109/TIT.1972.1054753}
%
\bibitem{beck-teboulle}
A.~Beck, M.~Teboulle (2003),
Mirror descent and nonlinear projected subgradient methods for convex
optimization.
\emph{Operations Research Letters} {\bf 31}(3) 167--175.
\url{https://doi.org/10.1016/S0167-6377(02)00231-6}
%
\bibitem{lagrmult}
D.~P.~Bertsekas (1996),
\emph{Constrained Optimization and Lagrange Multiplier Methods}.
Athena Scientific, Belmont, MA.
\bibitem{bertsekas-nlp}
D.~P.~Bertsekas (2016),
\emph{Nonlinear Programming} (third edition).
Athena Scientific, Belmont, MA.
%
\bibitem{blahut}
R.~E.~Blahut (1972),
Computation of channel capacity and rate-distortion functions.
\emph{IEEE Trans.\ Inform.\ Theory} {\bf 18}(4) 460--473.
\url{https://doi.org/10.1109/TIT.1972.1054855}
%
\bibitem{boege24} T.~Boege (2024),
   No Eleventh Conditional Ingleton Inequality.
   \emph{Experimental Mathematics}, Taylor \& Francis, {\bf 33}(4) 808--816.
   \url{https://doi.org/10.1080/10586458.2023.2294827}
%
\bibitem{boston}
N.~Boston, T.-T.~Nan (2020),
Violations of the Ingleton inequality and revising the four-atom conjecture.
    \emph{Kybernetika} {\bf 56}(5) 916--933.
    \url{https://doi.org/10.14736/kyb-2020-5-0916}
%
\bibitem{chang} J.~Chang (2026),
Improved Bounds on the Ingleton Score of Four Random Variables,
   \emph{arXiv preprint},
   \url{https://arxiv.org/abs/2610.05168}
%
\bibitem{keras}
F.~Chollet et al.\ (2015),
Keras.
\url{https://keras.io}
%
\bibitem{clarke}
F.~H.~Clarke (1983),
\emph{Optimization and Nonsmooth Analysis}.
Wiley, New York. (Reprinted by SIAM, Philadelphia, 1990.)
%
\bibitem{correia}
T.~Correia (2026),
Stabilization strictly enlarges the Ingleton region of a fair bit.
\emph{Zenodo preprint}, version 2.1.
\url{https://doi.org/10.5281/zenodo.25021542}
%
\bibitem{craven26} D.~A.~Craven (2026),
The Ingleton inequality holds for metacyclic groups and fails for
supersoluble groups,
\emph{Archiv der Mathematik} (2026).
\url{https://doi.org/10.1007/s00013-026-02308-0}
%
\bibitem{cs-short} L.~Csirmaz (2023),
A short proof of the Gács--Körner theorem,
 \emph{arXiv}  2306.14718 [math.PR]
 \url{https://doi.org/10.48550/arXiv.2306.14718}
%
\bibitem{w401K-data}
L.~Csirmaz, E.~P.~Csirmaz (2026),
Witness distributions for the lower envelope of the Ingleton region of the
$n=4$ necklace distribution on a $401\times401$ grid.
\emph{Zenodo} dataset.
\url{https://doi.org/10.5281/zenodo.24690985}
%
\bibitem{Csiszar.Korner} I.~Csisz\'ar, J.~K\"orner (1981),
  \emph{Information theory: coding theorems of discrete memoryless systems}.
  Academic Press, New York; Akad\'emiai Kiad\'o, Budapest.
%
\bibitem{DFZ11}
  R.~Dougherty, C.~Freiling, K.~Zeger (2011),
  {Non-Shannon information inequalities in four random variables}.
  \emph{arXiv} 1104.3602.
  \url{https://doi.org/10.48550/arXiv.1104.3602}
%
\bibitem{hestenes}
M.~R.~Hestenes (1969),
Multiplier and gradient methods.
\emph{J.\ Optim.\ Theory Appl.} {\bf 4}(5) 303--320.
\url{https://doi.org/10.1007/BF00927673}
%
\bibitem{horst-tuy}
R.~Horst, H.~Tuy (1996),
\emph{Global Optimization: Deterministic Approaches} (third edition).
Springer, Berlin.
%
\bibitem{ingleton}
 A.~W.~Ingleton (1971), 
 Representation of matroids.
In: D.~J.~A.~Welsh (ed.), \emph{Combinatorial Mathematics and its
Applications}, Academic Press, London, pp.~149--167.
%
\bibitem{adamopt}
D.~P.~Kingma, J.~Ba (2015),
  Adam: A Method for Stochastic Optimization.
  In: \emph{3rd International Conference on Learning Representations
  (ICLR 2015)}, San Diego, CA.
  \url{https://arxiv.org/abs/1412.6980} 
%
\bibitem{Li-Gamal}
C.~T.~Li, A.~El~Gamal (2018),
   Extended Gray--Wyner system with complementary causal side information.
  \emph{IEEE Trans.\ Inform.\ Theory} {\bf 64}(8) 5862--5878.
  \url{https://doi.org/10.1109/TIT.2017.2787182}
%
\bibitem{MMRV} K.~Makarychev, Yu.~Makarychev, A.~Romashchenko,
  N.~Vereshchagin (2002),
  A new class of non-Shannon-type inequalities for entropies.
  \emph{Comm. in Inf. and Systems} {\bf 2}(2) 147--166.
%
\bibitem{hassibi}
W.~Mao, M.~Thill, B.~Hassibi (2017),
On Ingleton-violating finite groups.
\emph{IEEE Trans.\ Inform.\ Theory} {\bf 63}(1) 183--200.
\url{https://doi.org/10.1109/tit.2016.2627530}
%
\bibitem{Ma.Stud}
  F.~Mat\'u\v{s}, M.~Studen\'y (1995),
  Conditional Independences among Four Random Variables I.
  \emph{Combinatorics, Probability and Computing}, {\bf 4}(3) pp 269--278.
  \url{https://doi.org/10.1017/S0963548300001644}
%
\bibitem{mat95}
   F.~Mat\'{u}\v{s} (1995),
   Conditional independences among four random variables II.
  \emph{Combinatorics, Probability and Computing},
  {\bf4}(4) pp 407--417.
%
\bibitem{mat99}
  F.~Mat\'{u}\v{s} (1999),
  Conditional independences among four random variables III:
  Final conclusion.
  \emph{Combinatorics, Probability and Computing}, {\bf8}(3) pp 269--276.
%
\bibitem{M.twocon} F.~Mat\'{u}\v{s} (2007),
   Two constructions on limits of entropy functions.
   \emph{IEEE Trans. Inform. Theory} {\bf 53} 320--330.
%
\bibitem{entreg}
  F.~Mat\'{u}\v{s}, L.~Csirmaz (2016),
   Entropy region and convolution.
   \emph{IEEE Trans.\ Inform.\ Theory} {\bf 62} 6007--6018.
%
\bibitem{MP20}
 R.~Matveev, J.~W.~Portegies (2020),
 Tropical probability theory and an application to the entropic cone. 
 \emph{Kybernetika}, {\bf56}(6) pp 1133--1153.
 \url{http://doi.org/10.14736/kyb-2020-6-1133}
%
\bibitem{matv-rom1} R.~Matveev, A.~Romashchenko (2026),
Structural properties of entropic vectors and stability of the Ingleton
inequality,
\emph{Information Geometry}, Springer, {\bf 9}(3) 931--963.
\url{https://doi.org/10.1007/s41884-026-00213-7}
%
\bibitem{MR-spectral}
R.~Matveev, A.~Romashchenko (2026),
Spectral conditions for the Ingleton inequality.
\emph{arXiv:2602.16536} [cs.IT]
\url{https://doi.org/10.48550/arXiv.2602.16536}
%
\bibitem{MR-beyond}
R.~Matveev, A.~Romashchenko (2026),
Beyond mutual information: extension  profiles and shape functions of random
variable pairs.
\emph{arXiv:2606.23849} [cs.IT]
\url{https://doi.org/10.48550/arXiv.2606.23849}
%
\bibitem{mordukhovich}
B.~S.~Mordukhovich (2006),
\emph{Variational Analysis and Generalized Differentiation I: Basic
Theory}.
Springer, Berlin.
%
\bibitem{nemirovski-yudin}
A.~S.~Nemirovsky, D.~B.~Yudin (1983),
\emph{Problem Complexity and Method Efficiency in Optimization}.
Wiley, Chichester.
%
\bibitem{nocedal-wright}
J.~Nocedal, S.~J.~Wright (2006),
\emph{Numerical Optimization} (second edition).
Springer, New York.
%
\bibitem{oxley}
  J.~Oxley (2011),
  \emph{Matroid Theory} (second edition).
  Oxford University Press, New York.
%
\bibitem{powell}
M.~J.~D.~Powell (1969),
A method for nonlinear constraints in minimization problems.
In: R.~Fletcher (ed.), \emph{Optimization}, Academic Press, London,
pp.~283--298.
%
\bibitem{tension}
M.~M.~Prabhakaran, V.~M.~Prabhakaran (2014),
Tension bounds for information complexity.
\emph{arXiv} 1408.6285.
\url{https://doi.org/10.48550/arXiv.1408.6285}
%
\bibitem{tension-tit}
V.~M.~Prabhakaran, M.~M.~Prabhakaran (2014),
Assisted common information with an application to secure two-party
sampling.
\emph{IEEE Trans.\ Inform.\ Theory} {\bf 60}(6) 3413--3434.
\url{https://doi.org/10.1109/TIT.2014.2316011}
%
\bibitem{riis}
S.~Riis (2026),
An almost-entropic Ingleton score below $-0.09738$: conditional
hashing of a binary parity structure.
\emph{Zenodo preprint}.
\url{https://doi.org/10.5281/zenodo.23662511}
%
\bibitem{rockafellar}
R.~T.~Rockafellar (1970),
\emph{Convex Analysis}.
Princeton University Press, Princeton, NJ.
%
\bibitem{rock73}
R.~T.~Rockafellar (1973),
The multiplier method of Hestenes and Powell applied to convex programming.
\emph{J.\ Optim.\ Theory Appl.} {\bf 12}(6) 555--562.
\url{https://doi.org/10.1007/BF00934777}
%
\bibitem{rock-wets}
R.~T.~Rockafellar, R.~J.-B.~Wets (1998),
\emph{Variational Analysis}.
Springer, Berlin.
%
\bibitem{backprop}
D.~E.~Rumelhart, G.~E.~Hinton, R.~J.~Williams (1986),
Learning representations by back-propagating errors.
\emph{Nature} {\bf 323} 533--536.
\url{https://doi.org/10.1038/323533a0}
%
\bibitem{studeny21}
M.~Studen\'y (2021), 
Conditional independence structures over four discrete random variables
revisited: conditional Ingleton inequalities.
\emph{IEEE Trans. Inf. Theory}, {\bf 67}(11)  7030--7049.
\url{https://doi.org/10.1109/TIT.2021.3104250}
%
\bibitem{yeung-book}
  R.~W.~Yeung (2002),
   \emph{A First Course in Information Theory}.
   Kluwer Academic/Plenum Publishers, New York.
%
\bibitem{optimizing}
S.~Zhang, N.~Liu, W.~Kang, H.~Permuter (2024),
Optimizing distributions for associated entropic vectors via generative
convolutional neural networks.
\emph{Entropy} {\bf 26}(8) 711.
\url{https://doi.org/10.3390/e26080711}
%
\bibitem{ZhY.ineq}
  Z.~Zhang and R.W.~Yeung (1998),
   On characterization of entropy function via information inequalities.
   \emph{IEEE Trans.\ Inform.\ Theory} {\bf 44} 1440--1452.
\end{thebibliography}
\end{document}